\documentclass[aps,prmaterials,reprint,superscriptaddress,floatfix,amsmath,amssymb,nofootinbib]{revtex4-2}

\usepackage{setspace, parskip, breakcites, hyphenat, graphicx, epstopdf, amsmath, amssymb,
	amsfonts, array, verbatim, url, subcaption, booktabs, multirow, etoolbox, siunitx, tikz,
	stackengine, textcomp, gensymb, tabularx}
\newcolumntype{H}{>{\setbox0=\hbox\bgroup}c<{\egroup}@{}}
\usepackage[toc,page,titletoc]{appendix}
\usepackage[inline]{enumitem}
\usepackage[version=4]{mhchem}
\usepackage[T1]{fontenc}
\usepackage[font=small,labelfont=bf]{caption}
\usetikzlibrary{shadings}
\usepackage[capitalise,nameinlink]{cleveref}
\crefname{supp}{Supplement}{Supplements}
\PassOptionsToPackage{hyphens}{url}

\date{\today}

\makeatletter\let\switch@array\relax\makeatother

\DeclareMathOperator*{\argmin}{arg\,min}

\newif\ifdraftnotes \draftnotestrue
	
\begin{document}

\title{Same accuracy, different physics? Model multiplicity in machine-learned structure--property relations}
\author{Mohammed Mahshook}
\author{Rudra Banerjee}
\email{rudrab@srmist.edu.in}
\affiliation{Department of Physics and Nanotechnology, SRM Institute of Science and Technology, Kattankulathur, Tamil
	Nadu, 603203, India}

\begin{abstract}
	Machine-learning models are increasingly used to extract structure--property relations, not only to predict
	properties. This presumes that the relation learned by the best model is determined by the data. We test this
	presumption for eight regressors from four model families on $25$ (property, database, descriptor-tier) settings
	from the Materials Project and JARVIS-DFT. In every setting two to six models lie within $0.05$ of the best test
	$R^2$. Interpreted with accumulated local effects, these near-optimal models typically share only two to eight of
	their ten most important descriptors, and where a smooth model is near-optimal, the shapes of its effects differ
	systematically from those of the tree models. The disagreement
	exceeds the variation due to hyperparameters, random seeds and training samples, and it persists for exact kernel
	models and among statistically tied models. It rarely amounts to contradictory physics: sign reversals are rare and
	small, and most of the disagreement is a reallocation of a shared trend among correlated descriptors. Summed over
	such descriptor groups, the near-optimal models agree on the decrease of the bulk modulus with volume, the
	exothermicity of halides and the gap-widening effect of wide-gap constituents, and targets generated from a known
	law are recovered at group level but divided arbitrarily within the group. Averaging the near-optimal models
	stabilises the explanation and lowers the error on held-out chemical families. Structure--property relations should
	therefore be read from descriptor groups on which the near-optimal set agrees, not from individual descriptors of a
	single best model.
\end{abstract}

\maketitle
%====================================================================
\section{Introduction}\label{sec:intro}

Machine learning has become a routine tool for predicting materials properties from composition and structure
\cite{butler2018,schmidt2019,ramprasad2017}. Increasingly it is also a tool for discovery: a model is trained, interpreted
with feature-attribution methods, and the learned dependence of the target on physically meaningful descriptors is read
as a structure--property relation or a design rule \cite{ghiringhelli2015,oviedo2022,prm_ensemble}. Model selection for
this purpose usually ends with the model of lowest test error \cite{dunn2020}, which is then interpreted.

This workflow assumes that the relation learned by the best model is fixed by the data. If several models of different
construction reach practically the same test error, the assumption can fail. The data then do not determine a single
function, and the extracted ``physics'' depends on which near-optimal model happened to rank first
\cite{lipton2018,rudin2019}. This is the Rashomon effect \cite{breiman2001}; the set of near-optimal models is the
Rashomon set \cite{fisher2019,semenova2022,dong2020,rudin2024}. The related notions of predictive multiplicity
\cite{marx2020,black2022,hsu2022} and underspecification \cite{damour2022} have been studied in general machine learning,
and the disagreement between explanation methods has been documented \cite{krishna2024,laberge2023}. In materials
science, the consequences for physical interpretation have received little attention. We noted the effect in passing in
a study of quantum-defect host materials \cite{prm_ensemble}. Materials science can, however, go further than general machine
learning, because it has physics to test the disagreement against: descriptors with a physical meaning, many of them
redundant by construction (several statistics of the same elemental property), known structure--property and
cross-property relations, and laws that can be planted in real descriptor data. We can therefore ask not only whether
near-optimal models disagree, but whether they disagree about the physics or only about how the same physics is
divided among descriptors.

We ask three questions.
(i) How wide is the set of near-optimal models in typical materials-property tasks?
(ii) Do its members learn the same structure--property relations?
(iii) Where they differ, is the difference physical, or is the same physics allocated differently among descriptors?
We train eight regressors from four model families on $25$ (property, database, descriptor-tier) settings, and,
for the five Materials Project tasks, exact kernel models in addition. We interpret
all of them with one model-agnostic method, accumulated local effects (ALE) \cite{apley2020}, which never evaluates a
model far from the data. We quantify their disagreement, and we test it at the level of individual descriptors and of
descriptor groups.

The answers are as follows. The near-optimal set is wide in every setting, and for the Materials Project tasks it
contains exact kernel models as accurate as the best tree model (Sec.~\ref{sec:perf}). Its members disagree on
descriptor importance and on the size and form of effects, with an organisation by model family that exceeds the
variation due to hyperparameters, random seed and training sample (Sec.~\ref{sec:results}). Sign reversals are rare and
small. Most of the disagreement is a reallocation of shared trends among correlated descriptors, and the trends are
recovered by every near-optimal model at group level (Sec.~\ref{sec:physics}). Where the members disagree even at
group level, as for the refractive index, their predictions still obey the expected cross-property relation; what
differs is the attribution. The DFT functional, targets with a known law and out-of-distribution splits serve as
controls (Sec.~\ref{sec:controls}). Section~\ref{sec:implications} discusses the
consequences for interpretable materials machine learning, and Sec.~\ref{sec:limitations} the limitations.

%====================================================================
\section{Rashomon sets and the scope of this study}\label{sec:rashomon}

For a hypothesis space $\mathcal F$, loss $\mathcal L$ and reference model $f^\star=\argmin_{f\in\mathcal F}\mathcal
	L(f)$, the Rashomon set at tolerance $\varepsilon$ is
\begin{equation}
	\mathcal R_\varepsilon = \bigl\{ f\in\mathcal F \;:\; \mathcal L(f)\le \mathcal L(f^\star)+\varepsilon \bigr\}.
	\label{eq:rashomon}
\end{equation}
Three choices define the scope of this study.

\emph{Cross-family sets.} Our $\mathcal F$ is the union of eight model families, each tuned and fitted once. We
therefore study multiplicity \emph{between} families, which is what a practitioner meets when choosing among standard
algorithms. Variation \emph{within} a family is the natural noise baseline. We measure it for the five Materials Project
tasks with $24$ hyperparameter variants per family (Sec.~\ref{sec:baseline}).

\emph{Tolerance.} We use $\varepsilon=0.05$ in test $R^2$. This is a practical tolerance, not a statistical one: it
collects the models a practitioner would regard as equally good. Inside $\mathcal R_{0.05}$ the largest root-mean-square
error (RMSE) exceeds the best by at most $20\,\%$ (Table~\ref{tab:perf}). With $10^3$--$10^4$ test materials, smaller
differences are statistically resolvable: a bootstrap of the test set (1000 resamples) leaves one to three models whose
RMSE cannot be distinguished from the best at $95\,\%$ confidence, and only the best model itself in $10$ of the $25$
settings. Our question is therefore not whether the near-optimal models are statistically equivalent. It is whether
models whose errors differ by a few per cent describe the same structure--property relations. The disagreement
reported below holds under five stricter membership rules, including the statistically tied set: for
$\varepsilon_{\rm ion}$, the two tied models \texttt{xgb} and \texttt{krrx} share one of their ten most important
descriptors (Sec.~S1 and Table~S5 of the Supplemental Material).

\emph{Membership.} In the main runs, membership is decided on the test set on which performance is reported; in the
runs of the within-family baseline, on a separate validation set (Sec.~\ref{sec:baseline}). Deciding it on the
cross-validated error instead, or searching fifty instead of six hyperparameter candidates per model, changes the
members in some settings but not the disagreement among them (Sec.~S1). No conclusion depends on a model lying exactly
inside or outside the boundary.

\emph{Model class.} We study models built on fixed, human-readable descriptors. They are the main route by which
machine learning yields structure--property relations that can be stated in physical terms, and on data sets of the
size used here they remain competitive with end-to-end models \cite{dunn2020}. Graph neural networks learn their own
representation from the crystal structure \cite{xie2018,chen2019megnet,choudhary2021alignn}. Their attributions refer
to atoms, bonds or learned embeddings rather than to named descriptors, and they need explanation methods of their own
\cite{ying2019gnnexplainer}. Whether near-optimal graph networks attribute a property to the same structural motifs is a
different question, which we do not address here. The underlying multiplicity is not specific to descriptor models:
underspecification has been documented for deep networks in general \cite{damour2022}.

%====================================================================
\section{Data, descriptors and models}\label{sec:design}

\subsection{Models}
Eight regressors are trained for every task with scikit-learn \cite{pedregosa2011} and XGBoost \cite{chen2016}. They are
random forest (\texttt{rf}) \cite{breiman2001rf}, extremely randomised trees (\texttt{extr}) \cite{geurts2006}, the
XGBoost random-forest variant (\texttt{xgbrf}), gradient-boosted trees (\texttt{xgb}) \cite{friedman2001,chen2016},
support-vector regression (\texttt{svr}) \cite{drucker1997}, kernel ridge regression (\texttt{krr}) \cite{saunders1998}, a
multilayer perceptron (\texttt{mlp}) \cite{rumelhart1986}, and $k$-nearest neighbours (\texttt{knn}) \cite{cover1967}. We
call \texttt{rf}, \texttt{extr}, \texttt{xgbrf} and \texttt{xgb} tree-based, and \texttt{svr}, \texttt{krr} and
\texttt{mlp} smooth. To keep the kernel models tractable for up to $4\times10^4$ training materials, \texttt{krr}
and \texttt{svr} are built on random Fourier features \cite{rahimi2007}: $2048$ or $4096$ features approximating a
Gaussian kernel, followed by ridge regression (\texttt{krr}) or a linear support-vector regressor with squared
$\epsilon$-insensitive loss (\texttt{svr}). They are therefore approximations of kernel ridge and support-vector
regression. For the five MP tasks, which have about $5\times10^3$ training materials, we also trained the exact
models, \texttt{krrx} (kernel ridge regression) and \texttt{svrx} (support-vector regression), both with a Gaussian
kernel, on the same split and with the same search, candidate values of $\gamma$, $\alpha$, $C$ and $\epsilon$, and ALE
protocol as their approximations; they count as smooth models. The \texttt{mlp} has one or two hidden layers ($128$, or $256$ and $128$ units), an $L_2$ penalty and early
stopping. Descriptors are standardised for the smooth models and \texttt{knn}. At tier~3 only the six models other
than \texttt{mlp} and \texttt{knn} were run.

For every model and task, hyperparameters are chosen by a randomised search over six candidates (four for
\texttt{xgbrf}), scored by the mean RMSE
of threefold cross-validation on the training set, and the selected model is refitted on the whole training set
(a larger search is tested in Sec.~S1 of the Supplemental Material). The test set is a random split of $20\,\%$ of the materials ($33\,\%$ for tier~3), with seed $42$. Classifiers trained on the same descriptors are described in Sec.~S3 of the Supplemental
Material.

\subsection{Databases, properties and descriptor tiers}
Two data sources are used. The Materials Project (MP) \cite{jain2013} supplies the refractive index $n$, the band gap
and the electronic, ionic and total dielectric constants ($\varepsilon_\infty$, $\varepsilon_{\rm ion}$,
$\varepsilon_{\rm tot}$) of $6\,779$ compounds within $0.1$ eV/atom of the convex hull, computed with the workflow of
Ref.~\cite{petousis2017}. For each MP property, values more than three interquartile ranges outside the quartiles are
removed ($0$ for the band gap, $158$ for $n$, $347$--$408$ for the dielectric constants). The JARVIS-DFT 3D dataset
(\texttt{cfid\_3d}) \cite{choudhary2020} supplies the formation energy per atom, the optB88vdW and TBmBJ band gaps,
the magnetic moment, the Voigt bulk and shear moduli $K_V$ and $G_V$, and the $n$- and $p$-type Seebeck coefficients,
without outlier removal. The maximum piezoelectric coefficient and the DFPT dielectric constant serve as negative
controls. For every property, materials with a missing target or descriptor are dropped.

Descriptors come in three tiers that differ in how completely they describe a material \cite{ghiringhelli2015}
(Table~\ref{tab:tiers}). Tiers~1 and~2 are nested: tier~2 adds $74$ local-order statistics to the $214$ compositional
descriptors of tier~1, and MP and JARVIS use the same $288$ tier-2 descriptors. The $25$ regression settings analysed
are listed in Table~\ref{tab:perf}. The TBmBJ gap and $G_V$ have not been run at tier~2, nor $E_f$ and $m$ at tier~1.
Polymorphs have identical compositional descriptors, so at tier~1 each JARVIS composition appears once, as its polymorph
with the lowest energy above the convex hull ($39\,059$ compositions, against $54\,743$ entries with tier-2
descriptors); the tier-1 settings therefore have fewer materials than the tier-2 settings.

\begin{table}[t]
	\caption{Descriptor tiers.}
	\label{tab:tiers}
	\centering
	\footnotesize
	\begin{tabular}{@{}p{0.25\columnwidth}p{0.69\columnwidth}@{}}
		\toprule
		Tier                      & Descriptors                                                                                                                                                                                                                                                                                                                                                                                \\
		\midrule
		1: Compositional          & Composition only ($214$): Magpie element-property statistics \cite{ward2016,meredig2014}, valence-electron counts and fractions, atomic-orbital energies, element fractions, stoichiometric norms.                                                                                                                                                                                         \\[2pt]
		2: Optimally complete     & Tier~1 plus the mean and standard deviation of $37$ \texttt{OPSiteFingerprint} local-order parameters \cite{zimmermann2020}, from matminer's \texttt{SiteStatsFingerprint} \cite{ward2018} ($288$). Designed to distinguish every distinct entry of the database: of the $6\,779$ MP entries, all but two sets of polymorphs (BN, CrSi$_2$; six entries) have distinct descriptor vectors. \\[2pt]
		3: Theoretically complete & The classical-force-field-inspired descriptors (CFID) of JARVIS \cite{choudhary2018} ($1557$).                                                                                                                                                                                                                                                                                             \\
		\bottomrule
	\end{tabular}
\end{table}

%====================================================================
\section{Methods}\label{sec:method}

\subsection{Accumulated local effects}
Partial-dependence plots \cite{friedman2001,goldstein2015} average predictions over the marginal distribution of the
other descriptors. With correlated descriptors they therefore evaluate the model at unphysical combinations, such as a
high density together with a large volume per atom \cite{hooker2007,hooker2021}. ALE \cite{apley2020} accumulates
\emph{local} changes of the prediction, computed only on observations that lie in a narrow interval of the descriptor of
interest. For a fitted model $\hat f$ and descriptor $j$,
\begin{equation}
	\tilde f_{j,\mathrm{ALE}}(x)=\int_{z_{0,j}}^{x}\mathbb E\!\left[\left.\frac{\partial \hat f(X_j,\mathbf X_{\setminus j})}{\partial X_j}\,\right|\,X_j=z\right]\mathrm dz ,
	\label{eq:ale_cont}
\end{equation}
and the centred ALE is $f_{j,\mathrm{ALE}}(x)=\tilde f_{j,\mathrm{ALE}}(x)-\mathbb E[\tilde f_{j,\mathrm{ALE}}(X_j)]$.
The range of $x_j$ is divided at empirical quantiles into $K\le20$ intervals $N_j(k)=(z_{k-1,j},z_{k,j}]$ with $n_j(k)$
observations, and
\begin{multline}
	\hat f_{j,\mathrm{ALE}}(x)=\sum_{k=1}^{k_j(x)}\frac{1}{n_j(k)}\sum_{i:\,x^{(i)}_j\in N_j(k)}\Bigl[\hat f\bigl(z_{k,j},\mathbf x^{(i)}_{\setminus j}\bigr)\\
		-\hat f\bigl(z_{k-1,j},\mathbf x^{(i)}_{\setminus j}\bigr)\Bigr]-\hat c_j ,
	\label{eq:ale_est}
\end{multline}
where $\hat c_j$ centres the curve on the data. ALE is evaluated on the held-out test set. The bin edges are quantiles
of the whole test set, and the local differences are averaged over a resample of $70\,\%$ of it, drawn with
replacement, as in the implementation of Ref.~\cite{flora2022}, which we use or reproduce exactly. All models of a
setting share the same evaluation sample and the same bins, so their curves are directly comparable. Recomputing the
ALE on the whole test set for the five MP tasks changes little: for every near-optimal model the importance vectors
of the two evaluations have a Spearman correlation of at least $0.96$ and share at least seven of their ten most
important descriptors, and the median shape distance and top-ten Jaccard index of each near-optimal set change by at
most $0.03$ and $0.07$. About a third of
the descriptors, mostly fractions of rare elements, take a single value on so much of the test set that their quantile
binning has one interval. Their ALE is identically zero in every model, and we exclude them from all summaries; $p$
in Table~\ref{tab:perf} counts the remaining descriptors. ALE is a
first-order, global summary. When descriptors are redundant it cannot decide by itself how a shared effect is divided
among them; this turns out to be central (Sec.~\ref{sec:physics}).

\subsection{Summaries of an ALE curve}
For model $m$ and descriptor $j$ we use three numbers. The \emph{importance} is the total vertical extent of the curve
\cite{greenwell2018,flora2022},
\begin{equation}
	I_j^{(m)}=\max_{k}\hat f^{(m)}_{j,\mathrm{ALE}}(z_{k,j})-\min_{k}\hat f^{(m)}_{j,\mathrm{ALE}}(z_{k,j}).
	\label{eq:ale_imp}
\end{equation}
Since the range can be set by sparsely populated end bins, we repeat the comparison of rankings with the
data-weighted standard deviation of the effect (Sec.~\ref{sec:res_quant}). Because it is derived from ALE, the
importance inherits ALE's robustness to correlated descriptors, unlike permutation importance
\cite{breiman2001rf,fisher2019,strobl2008,gregorutti2017} or SHAP with an interventional background \cite{lundberg2017}.
The \emph{net effect} $\Delta\mathrm{ALE}_j^{(m)}=\hat f^{(m)}_{j,\mathrm{ALE}}(z_{K,j})-\hat f^{(m)}_{j,\mathrm{ALE}}(z_{0,j})$
compares the two ends of the range. The end bins are often sparsely populated, so we also use a data-weighted
\emph{trend}. Writing $g^{(m)}_j(\mathbf x_i)=\hat f^{(m)}_{j,\mathrm{ALE}}(x_{ij})$ for the first-order effect at sample
$i$, the trend is
\begin{equation}
	\beta_j^{(m)}=\frac{\operatorname{cov}_i\bigl[g^{(m)}_j(\mathbf x_i),\,a_{ij}\bigr]}{\sqrt{\operatorname{var}_i a_{ij}}},
	\label{eq:trend}
\end{equation}
the least-squares slope of the effect against the standardised descriptor $a_{ij}$, in target units per standard
deviation (SD). Every sample counts once, so a few samples in a tail bin cannot dominate $\beta$.

\subsection{Disagreement between curves}
For two models $a,b$ we measure shape disagreement by the weighted correlation distance
\begin{equation}
	D_{\mathrm{shape}}^{(ab)}(j)=\sqrt{2\bigl(1-\rho_w[\hat f^{(a)}_{j,\mathrm{ALE}},\hat f^{(b)}_{j,\mathrm{ALE}}]\bigr)}\in[0,2],
	\label{eq:dshape}
\end{equation}
where $\rho_w$ is the Pearson correlation over bins weighted by $n_j(k)$. It is insensitive to amplitude and offset, and
it is $0$ for identical shapes, $\sqrt2$ for uncorrelated shapes and $2$ for mirror images. For a set of models we
report one median over all pairs of models and the twenty descriptors with the largest mean importance among those
models (the members of $\mathcal R_{0.05}$ unless stated otherwise), excluding flat curves; restricted to tree--tree or
tree--smooth pairs, the same median gives the family values of Table~\ref{tab:quant}. For a single pair, the twenty
descriptors are those with the largest mean importance in the pair.
In every real setting these twenty descriptors have a mean importance of at least $0.05$ times the best test RMSE
(with one exception in one setting), so the median is not set by curves that are small against the model error. For
the known-law targets of Sec.~\ref{sec:knownlaw}, where this does not hold, we also give the median over the
descriptors above that floor.
Importance rankings are compared by the Spearman correlation of the importance vectors over all analysed descriptors
and by the Jaccard index of the top-ten lists. A \emph{sign conflict} is declared for descriptor $j$ when two members have trends of opposite sign,
both exceeding $\tau=0.05\times$ the best test RMSE per SD.

\subsection{Descriptor groups}
To test whether a disagreement is a reallocation among redundant descriptors, we sum first-order effects over a group
$G$, $g^{(m)}_G(\mathbf x_i)=\sum_{j\in G}g^{(m)}_j(\mathbf x_i)$, and compute the group trend $\beta^{(m)}_G$ as in
Eq.~\eqref{eq:trend}, with $a_{i}$ replaced by the first principal component of the standardised members of $G$. For
the groups of Sec.~\ref{sec:physics} this component carries $50$--$97\,\%$ of the variance of the standardised
descriptors ($67\,\%$ for the halide group and $83$--$86\,\%$ for the elemental-gap groups). Replacing it by an
equal-weight axis, or by the axis of any single descriptor of the group, changes the sign of no member's group trend
and none of the conclusions on agreement or conflict (Table~S4 of the Supplemental Material). Groups
are either chemically motivated (Sec.~\ref{sec:physics}) or obtained systematically by average-linkage clustering of the
descriptors with distance $1-|\rho_s|$, cut at $|\rho_s|=0.8$, where $\rho_s$ is the Spearman correlation on the
evaluation sample. The sum of first-order effects is the additive part of the group effect. It is the natural object
when, as here, the models are compared on the same descriptors and data.

%====================================================================
\section{Near-optimal sets are wide}\label{sec:perf}

\begin{table*}[t]
	\caption{The $25$ regression settings. $N$: test materials (also the ALE evaluation set); $p$: descriptors with a
		non-trivial ALE. Best: model with the highest test $R^2$, and its RMSE. $|\mathcal R|$ and members: models within
		$0.05$ of the best $R^2$, best first. RMSE ratio: largest RMSE inside $\mathcal R_{0.05}$ divided by the best RMSE
		(in brackets: over all models). $n_{\rm tie}$: models whose RMSE is not distinguishable from the best by a
		bootstrap of the test set ($95\,\%$). DB: MP, Materials Project; J, JARVIS-DFT. Tiers as in
		Table~\ref{tab:tiers}. The cross-validation and test metrics of every model, including the negative controls, are
		given in Table~S1 of the Supplemental Material.}
	\label{tab:perf}
	\centering
	\footnotesize
	\setlength{\tabcolsep}{3.5pt}
	\begin{tabular}{@{}lll rr lr c l c c@{}}
		\toprule
		Property                & DB & Tier & $N$   & $p$  & Best, $R^2$         & RMSE  & $|\mathcal R|$ & Members of $\mathcal R_{0.05}$                                                       & RMSE ratio   & $n_{\rm tie}$ \\
		\midrule
		$n$                     & MP & T2   & 1325  & 158  & \texttt{xgb} 0.887  & 0.239 & 6              & \texttt{xgb}, \texttt{extr}, \texttt{rf}, \texttt{svr}, \texttt{krrx}, \texttt{svrx} & 1.20\,[1.41] & 3             \\
		$E_g$ (eV)              & MP & T2   & 1356  & 160  & \texttt{xgb} 0.862  & 0.627 & 5              & \texttt{xgb}, \texttt{extr}, \texttt{rf}, \texttt{krrx}, \texttt{svrx}               & 1.15\,[1.45] & 1             \\
		$\varepsilon_\infty$    & MP & T2   & 1285  & 160  & \texttt{xgb} 0.871  & 1.1   & 6              & \texttt{xgb}, \texttt{extr}, \texttt{mlp}, \texttt{rf}, \texttt{krrx}, \texttt{svrx} & 1.17\,[1.39] & 2             \\
		$\varepsilon_{\rm ion}$ & MP & T2   & 1275  & 164  & \texttt{xgb} 0.571  & 4.01  & 5              & \texttt{xgb}, \texttt{extr}, \texttt{mlp}, \texttt{rf}, \texttt{krrx}                & 1.05\,[1.14] & 2             \\
		$\varepsilon_{\rm tot}$ & MP & T2   & 1287  & 159  & \texttt{extr} 0.629 & 5.16  & 4              & \texttt{extr}, \texttt{rf}, \texttt{xgb}, \texttt{krrx}                              & 1.06\,[1.15] & 2             \\
		$E_g^{\rm optB88}$ (eV) & J  & T1   & 7812  & 94   & \texttt{xgb} 0.850  & 0.522 & 3              & \texttt{xgb}, \texttt{extr}, \texttt{rf}                                             & 1.03\,[1.40] & 2             \\
		$E_g^{\rm optB88}$ (eV) & J  & T2   & 10949 & 169  & \texttt{xgb} 0.898  & 0.461 & 4              & \texttt{xgb}, \texttt{extr}, \texttt{rf}, \texttt{mlp}                               & 1.18\,[1.60] & 2             \\
		$E_g^{\rm optB88}$ (eV) & J  & T3   & 17941 & 1337 & \texttt{xgb} 0.818  & 0.593 & 3              & \texttt{xgb}, \texttt{extr}, \texttt{rf}                                             & 1.12\,[1.46] & 1             \\
		$E_g^{\rm mBJ}$ (eV)    & J  & T1   & 2436  & 91   & \texttt{xgb} 0.812  & 0.962 & 3              & \texttt{xgb}, \texttt{extr}, \texttt{rf}                                             & 1.03\,[1.21] & 1             \\
		$E_g^{\rm mBJ}$ (eV)    & J  & T3   & 5863  & 1316 & \texttt{xgb} 0.786  & 1.09  & 3              & \texttt{xgb}, \texttt{extr}, \texttt{rf}                                             & 1.04\,[1.25] & 2             \\
		$E_f$ (eV/atom)         & J  & T2   & 10949 & 169  & \texttt{xgb} 0.966  & 0.202 & 4              & \texttt{xgb}, \texttt{mlp}, \texttt{extr}, \texttt{rf}                               & 1.18\,[1.96] & 1             \\
		$E_f$ (eV/atom)         & J  & T3   & 17941 & 1337 & \texttt{xgb} 0.954  & 0.233 & 3              & \texttt{xgb}, \texttt{extr}, \texttt{rf}                                             & 1.20\,[1.77] & 1             \\
		$m$ ($\mu_B$)           & J  & T2   & 10264 & 166  & \texttt{extr} 0.785 & 0.914 & 3              & \texttt{extr}, \texttt{xgb}, \texttt{rf}                                             & 1.03\,[1.37] & 2             \\
		$m$ ($\mu_B$)           & J  & T3   & 16812 & 1331 & \texttt{xgb} 0.726  & 1.02  & 2              & \texttt{xgb}, \texttt{extr}                                                          & 1.05\,[1.37] & 1             \\
		$K_V$ (GPa)             & J  & T1   & 2525  & 93   & \texttt{xgb} 0.757  & 30.9  & 4              & \texttt{xgb}, \texttt{extr}, \texttt{rf}, \texttt{mlp}                               & 1.04\,[1.19] & 3             \\
		$K_V$ (GPa)             & J  & T2   & 3855  & 164  & \texttt{xgb} 0.833  & 26.7  & 4              & \texttt{xgb}, \texttt{extr}, \texttt{rf}, \texttt{mlp}                               & 1.07\,[1.27] & 1             \\
		$K_V$ (GPa)             & J  & T3   & 6359  & 1275 & \texttt{xgb} 0.839  & 26.5  & 3              & \texttt{xgb}, \texttt{extr}, \texttt{rf}                                             & 1.04\,[1.25] & 1             \\
		$G_V$ (GPa)             & J  & T1   & 2525  & 93   & \texttt{extr} 0.643 & 20.3  & 3              & \texttt{extr}, \texttt{rf}, \texttt{xgb}                                             & 1.01\,[1.16] & 3             \\
		$G_V$ (GPa)             & J  & T3   & 6359  & 1275 & \texttt{xgb} 0.759  & 19    & 3              & \texttt{xgb}, \texttt{extr}, \texttt{rf}                                             & 1.05\,[1.32] & 1             \\
		$S_n$ ($\mu$V/K)        & J  & T1   & 3251  & 85   & \texttt{xgb} 0.615  & 82.8  & 3              & \texttt{xgb}, \texttt{extr}, \texttt{rf}                                             & 1.01\,[1.18] & 3             \\
		$S_n$ ($\mu$V/K)        & J  & T2   & 4572  & 161  & \texttt{xgb} 0.665  & 80.3  & 3              & \texttt{xgb}, \texttt{extr}, \texttt{rf}                                             & 1.04\,[1.25] & 2             \\
		$S_n$ ($\mu$V/K)        & J  & T3   & 7473  & 1346 & \texttt{xgb} 0.538  & 93    & 3              & \texttt{xgb}, \texttt{extr}, \texttt{rf}                                             & 1.04\,[1.18] & 1             \\
		$S_p$ ($\mu$V/K)        & J  & T1   & 3251  & 85   & \texttt{xgb} 0.746  & 89.7  & 3              & \texttt{xgb}, \texttt{extr}, \texttt{rf}                                             & 1.00\,[1.18] & 3             \\
		$S_p$ ($\mu$V/K)        & J  & T2   & 4572  & 161  & \texttt{xgb} 0.793  & 82.8  & 3              & \texttt{xgb}, \texttt{extr}, \texttt{rf}                                             & 1.03\,[1.32] & 2             \\
		$S_p$ ($\mu$V/K)        & J  & T3   & 7473  & 1346 & \texttt{xgb} 0.682  & 102   & 3              & \texttt{xgb}, \texttt{extr}, \texttt{rf}                                             & 1.04\,[1.23] & 2             \\
		\bottomrule
	\end{tabular}
\end{table*}

Table~\ref{tab:perf} lists the $25$ settings. In every setting $\mathcal R_{0.05}$ contains two to six models, and
the largest RMSE inside it exceeds the best by $0$--$20\,\%$. The best model is \texttt{xgb} in $22$ settings and
\texttt{extr} in the other three; with a larger hyperparameter search an exact kernel model edges past \texttt{xgb}, by $0.001$ in $R^2$, for
$n$ and $\varepsilon_\infty$ (Sec.~S1). \texttt{rf}, \texttt{extr} and \texttt{xgb} are inside $\mathcal R_{0.05}$ in every
setting, except \texttt{rf} for the magnetic moment at tier~3. A smooth model is inside in nine settings:
\texttt{mlp} for $\varepsilon_\infty$, $\varepsilon_{\rm ion}$, the optB88vdW gap and $E_f$ at tier~2, and $K_V$ at
tiers~1 and~2, \texttt{svr} for $n$, and the exact kernel models for every MP task (\texttt{krrx} for all five,
\texttt{svrx} for $n$, $E_g$ and $\varepsilon_\infty$). \texttt{xgbrf}, the approximate \texttt{krr} and \texttt{knn}
are never inside. The
piezoelectric coefficient and the DFPT dielectric constant are negative controls: no model reaches $R^2>0.34$, and we
do not interpret them.

Two features of the near-optimal sets matter for what follows. First, three tree-based models are near-optimal almost
everywhere, so disagreement among them cannot be blamed on a weak model. Second, whether a smooth model is near-optimal depends on how it is built, not on the model class. The
random-feature approximations \texttt{krr} and \texttt{svr} are inside $\mathcal R_{0.05}$ only once, but the exact
kernel models, trained with the same candidate hyperparameters, are inside for all five MP tasks, and for the refractive
index \texttt{svrx} is as accurate as the best tree model ($R^2=0.887$ for both). With a different hyperparameter grid,
approximate \texttt{krr}, \texttt{svr} and \texttt{mlp} variants are also near-optimal for all five MP tasks
(Sec.~\ref{sec:baseline}). The JARVIS settings, where only the approximations could be trained, therefore probably
understate the number of smooth members.

%====================================================================
\section{Near-optimal models learn different relations}\label{sec:results}

\subsection{Which descriptors matter}\label{sec:res_imp}

For the refractive index, $\mathcal R_{0.05}$ contains three tree models, \texttt{xgb}, \texttt{extr} and
\texttt{rf}, and three kernel models, \texttt{svr} and the exact \texttt{svrx} and \texttt{krrx} (test $R^2$ of
$0.887$, $0.881$, $0.866$, $0.839$, $0.887$ and $0.864$). Their top-ten lists overlap weakly
(Table~\ref{tab:overlap}). Each pair of tree models shares five of its ten most important descriptors, a kernel model
shares zero to four with each tree model, and no descriptor appears in all six lists. The \texttt{xgb} list is led by
the $p$-electron fraction and the HOMO level, followed by $d$-electron statistics. The \texttt{svrx} list, equally
accurate, is led by the phosphorus fraction and the spread of $p$-valence and unfilled-orbital counts, and contains the
Ba, Te and S fractions and a local-order parameter; \texttt{svr} has a similar list (six descriptors in common with
\texttt{svrx}), and \texttt{krrx} is led by $p$-valence statistics and the K, Rb and Cs fractions. A practitioner
interpreting \texttt{xgb} would describe the refractive index by $p$-electron count and the HOMO level; one interpreting
\texttt{svrx} would describe it by which pnictogens, chalcogens and heavy cations are present and how unevenly the
$p$ electrons are distributed. Over the $158$ analysed descriptors, the importance vectors of the members have a median
Spearman correlation of only $0.38$.

\begin{table}[t]
	\caption{Overlap of the ten descriptors with the highest ALE importance (Eq.~\ref{eq:ale_imp}) for the refractive
		index (MP, tier~2), for every pair of members of $\mathcal R_{0.05}$.}
	\label{tab:overlap}
	\centering
	\small
	\begin{tabular}{@{}lccc@{}}
		\toprule
		Pair of models                 & Shared (of 10) & Union & Jaccard index \\
		\midrule
		\texttt{xgb} -- \texttt{extr}  & 5              & 15    & 0.33          \\
		\texttt{xgb} -- \texttt{rf}    & 5              & 15    & 0.33          \\
		\texttt{xgb} -- \texttt{svr}   & 2              & 18    & 0.11          \\
		\texttt{xgb} -- \texttt{svrx}  & 3              & 17    & 0.18          \\
		\texttt{xgb} -- \texttt{krrx}  & 2              & 18    & 0.11          \\
		\texttt{extr} -- \texttt{rf}   & 5              & 15    & 0.33          \\
		\texttt{extr} -- \texttt{svr}  & 2              & 18    & 0.11          \\
		\texttt{extr} -- \texttt{svrx} & 4              & 16    & 0.25          \\
		\texttt{extr} -- \texttt{krrx} & 0              & 20    & 0.00          \\
		\texttt{rf} -- \texttt{svr}    & 1              & 19    & 0.05          \\
		\texttt{rf} -- \texttt{svrx}   & 2              & 18    & 0.11          \\
		\texttt{rf} -- \texttt{krrx}   & 2              & 18    & 0.11          \\
		\texttt{svr} -- \texttt{svrx}  & 6              & 14    & 0.43          \\
		\texttt{svr} -- \texttt{krrx}  & 2              & 18    & 0.11          \\
		\texttt{svrx} -- \texttt{krrx} & 1              & 19    & 0.05          \\
		\bottomrule
	\end{tabular}
\end{table}

\begin{figure*}[t]
	\centering
	\begin{subfigure}{0.49\textwidth}
		\includegraphics[width=\linewidth]{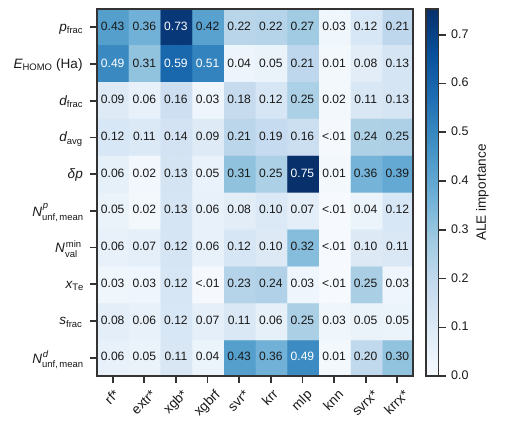}
		\caption{}\label{fig:heat_n}
	\end{subfigure}\hfill
	\begin{subfigure}{0.49\textwidth}
		\includegraphics[width=\linewidth]{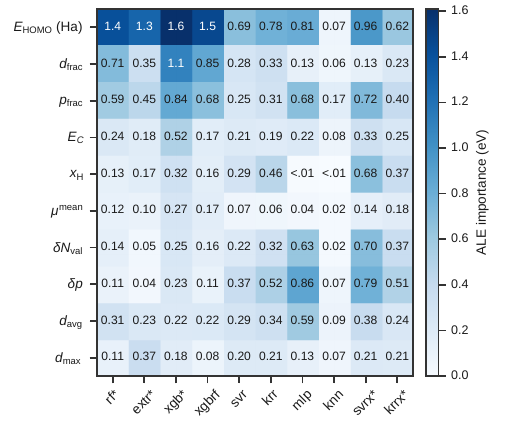}
		\caption{}\label{fig:heat_eg}
	\end{subfigure}\\[2pt]
	\begin{subfigure}{0.49\textwidth}
		\includegraphics[width=\linewidth]{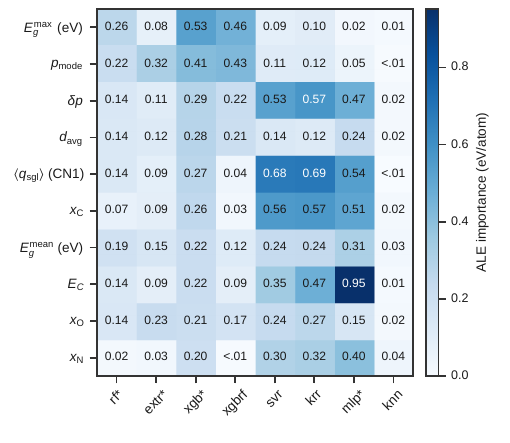}
		\caption{}\label{fig:heat_ef}
	\end{subfigure}\hfill
	\begin{subfigure}{0.49\textwidth}
		\includegraphics[width=\linewidth]{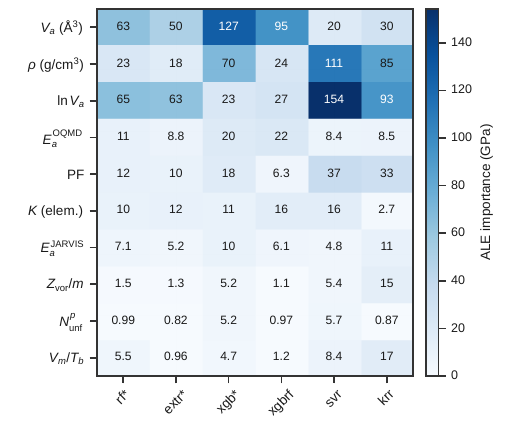}
		\caption{}\label{fig:heat_kv}
	\end{subfigure}
	\caption{ALE importance (Eq.~\ref{eq:ale_imp}) of the ten most important descriptors of the reference model
	\texttt{xgb} for all models, in units of the target: (\protect\subref{fig:heat_n}) refractive index (MP, tier~2),
	(\protect\subref{fig:heat_eg}) band gap (MP, tier~2; eV), (\protect\subref{fig:heat_ef}) formation energy (JARVIS, tier~2; eV/atom),
	(\protect\subref{fig:heat_kv}) bulk modulus (JARVIS, tier~3; GPa). Asterisks mark members of $\mathcal R_{0.05}$. In
	(\protect\subref{fig:heat_kv}),
	$V_a$: volume per atom, $\rho$: density, PF: packing fraction, $K$: elemental bulk modulus,
	$E_a^{\mathrm{OQMD}}$ \cite{kirklin2015} and $E_a^{\mathrm{JARVIS}}$: energies per atom, $Z_{\rm vor}/m$: Voronoi
	coordination over atomic mass, $V_m/T_b$: molar volume over boiling point; $x_X$: atomic fraction of element $X$.}
	\label{fig:heat}
\end{figure*}

Figure~\ref{fig:heat} shows how every model weights the ten descriptors that \texttt{xgb}, the most frequent best model,
ranks highest. If the models had learned equivalent functions, each row would have a uniform colour. None does.
\begin{itemize}
	\item \emph{Refractive index} [Fig.~\ref{fig:heat_n}]: the $p$-electron fraction has importance $0.73$ in
	      \texttt{xgb}, $0.36$--$0.43$ in the other tree members and $0.12$--$0.22$ in the kernel members; the HOMO level
	      $0.59$ in \texttt{xgb} and $0.49$ in \texttt{rf}, but $0.04$--$0.13$ in the kernel members.
	\item \emph{Band gap} [Fig.~\ref{fig:heat_eg}]: even among the three tree members, the $d$-electron fraction
	      has importance $0.35$ eV in \texttt{extr} and $1.10$ eV in \texttt{xgb}, and the band centre $0.18$ and $0.52$ eV.
	\item \emph{Formation energy} [Fig.~\ref{fig:heat_ef}]: the maximum elemental gap carries $0.53$ eV/atom in
	      \texttt{xgb}, $0.08$ in \texttt{extr} and $0.02$ in \texttt{mlp}. Conversely, the mean single-bond order parameter
	      and the carbon fraction reach $0.54$ and $0.51$ eV/atom in \texttt{mlp}, against $0.07$--$0.27$ in the tree members.
	\item \emph{Bulk modulus} [Fig.~\ref{fig:heat_kv}]: among the three tree members, $V_a$ carries $127$ GPa in
	      \texttt{xgb} and $50$ GPa in \texttt{extr}, and $\ln V_a$ the reverse ($23$ GPa in \texttt{xgb}, $63$--$65$ GPa
	      in \texttt{extr} and \texttt{rf}).
\end{itemize}
Even on its own top descriptors, the reference model is not a proxy for the other near-optimal models, within the tree
family as well as between families.

%--------------------------------------------------------------------
\subsection{Amplitude, functional form and sign}\label{sec:res_grids}

\begin{figure*}[t]
	\captionsetup[subfigure]{margin={0.30\linewidth,0pt}}  % centres (a), (b), ... under the plot box: left margin = L - R of the box (BOXES in make_figures_new.py)
	\centering
	\includegraphics[width=\textwidth]{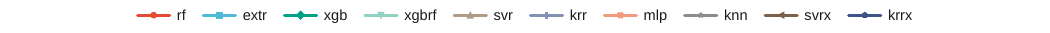}\\[2pt]
	\begin{subfigure}{0.195\textwidth}
		\includegraphics[width=\linewidth]{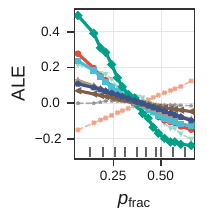}
		\caption{}\label{fig:grid_n_a}
	\end{subfigure}\hfill
	\begin{subfigure}{0.195\textwidth}
		\includegraphics[width=\linewidth]{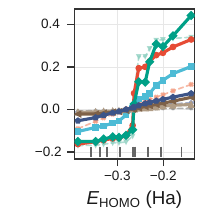}
		\caption{}\label{fig:grid_n_b}
	\end{subfigure}\hfill
	\begin{subfigure}{0.195\textwidth}
		\includegraphics[width=\linewidth]{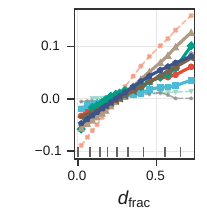}
		\caption{}\label{fig:grid_n_c}
	\end{subfigure}\hfill
	\begin{subfigure}{0.195\textwidth}
		\includegraphics[width=\linewidth]{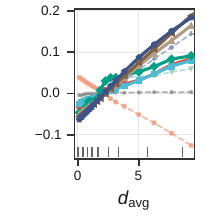}
		\caption{}\label{fig:grid_n_d}
	\end{subfigure}\hfill
	\begin{subfigure}{0.195\textwidth}
		\includegraphics[width=\linewidth]{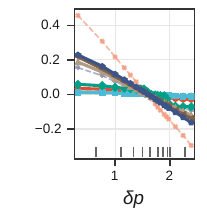}
		\caption{}\label{fig:grid_n_e}
	\end{subfigure}\\[2pt]
	\begin{subfigure}{0.195\textwidth}
		\includegraphics[width=\linewidth]{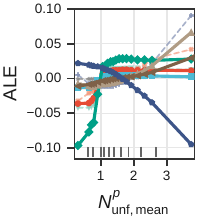}
		\caption{}\label{fig:grid_n_f}
	\end{subfigure}\hfill
	\begin{subfigure}{0.195\textwidth}
		\includegraphics[width=\linewidth]{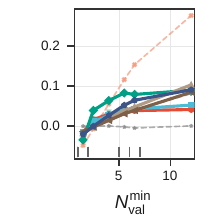}
		\caption{}\label{fig:grid_n_g}
	\end{subfigure}\hfill
	\begin{subfigure}{0.195\textwidth}
		\includegraphics[width=\linewidth]{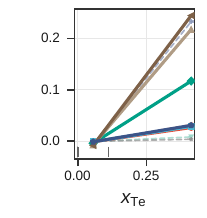}
		\caption{}\label{fig:grid_n_h}
	\end{subfigure}\hfill
	\begin{subfigure}{0.195\textwidth}
		\includegraphics[width=\linewidth]{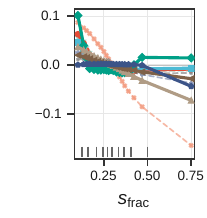}
		\caption{}\label{fig:grid_n_i}
	\end{subfigure}\hfill
	\begin{subfigure}{0.195\textwidth}
		\includegraphics[width=\linewidth]{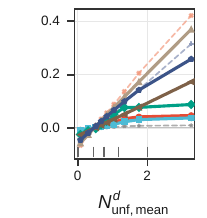}
		\caption{}\label{fig:grid_n_j}
	\end{subfigure}
	\caption{ALE curves of the ten descriptors ranked highest by \texttt{xgb}, for the refractive index (MP, tier~2), in
		order of decreasing importance, (\protect\subref{fig:grid_n_a}) to (\protect\subref{fig:grid_n_j}); each panel has its own axis ranges (importances are compared in Fig.~\ref{fig:heat}). Solid lines: members of $\mathcal R_{0.05}$; dashed: other models. Grey ticks: deciles
		of the descriptor distribution. $\delta$: mean absolute deviation; $N_{\rm unf}$: unfilled orbitals.}
	\label{fig:grid_n}
\end{figure*}

\begin{figure*}[t]
	\captionsetup[subfigure]{margin={0.30\linewidth,0pt}}  % centres (a), (b), ... under the plot box: left margin = L - R of the box (BOXES in make_figures_new.py)
	\centering
	\includegraphics[width=\textwidth]{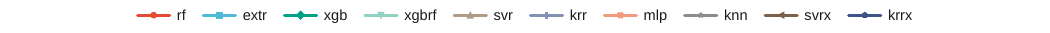}\\[2pt]
	\begin{subfigure}{0.195\textwidth}
		\includegraphics[width=\linewidth]{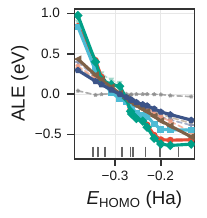}
		\caption{}\label{fig:grid_bg_a}
	\end{subfigure}\hfill
	\begin{subfigure}{0.195\textwidth}
		\includegraphics[width=\linewidth]{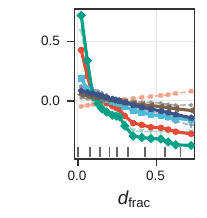}
		\caption{}\label{fig:grid_bg_b}
	\end{subfigure}\hfill
	\begin{subfigure}{0.195\textwidth}
		\includegraphics[width=\linewidth]{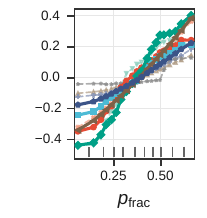}
		\caption{}\label{fig:grid_bg_c}
	\end{subfigure}\hfill
	\begin{subfigure}{0.195\textwidth}
		\includegraphics[width=\linewidth]{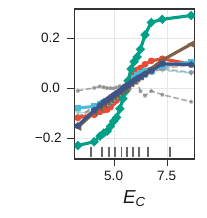}
		\caption{}\label{fig:grid_bg_d}
	\end{subfigure}\hfill
	\begin{subfigure}{0.195\textwidth}
		\includegraphics[width=\linewidth]{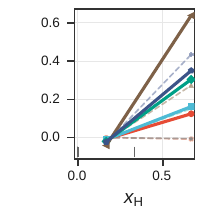}
		\caption{}\label{fig:grid_bg_e}
	\end{subfigure}\\[2pt]
	\begin{subfigure}{0.195\textwidth}
		\includegraphics[width=\linewidth]{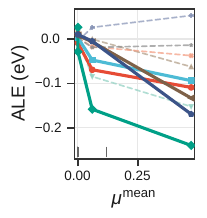}
		\caption{}\label{fig:grid_bg_f}
	\end{subfigure}\hfill
	\begin{subfigure}{0.195\textwidth}
		\includegraphics[width=\linewidth]{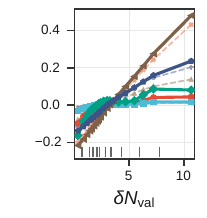}
		\caption{}\label{fig:grid_bg_g}
	\end{subfigure}\hfill
	\begin{subfigure}{0.195\textwidth}
		\includegraphics[width=\linewidth]{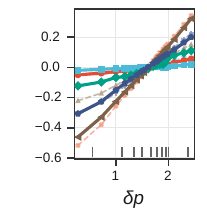}
		\caption{}\label{fig:grid_bg_h}
	\end{subfigure}\hfill
	\begin{subfigure}{0.195\textwidth}
		\includegraphics[width=\linewidth]{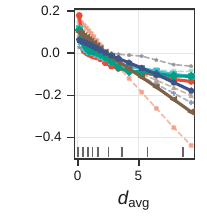}
		\caption{}\label{fig:grid_bg_i}
	\end{subfigure}\hfill
	\begin{subfigure}{0.195\textwidth}
		\includegraphics[width=\linewidth]{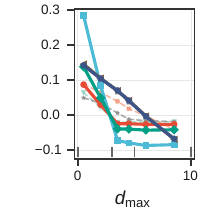}
		\caption{}\label{fig:grid_bg_j}
	\end{subfigure}
	\caption{As Fig.~\ref{fig:grid_n}, for the band gap (MP, tier~2), in eV. $\mu$: elemental magnetic moment.}
	\label{fig:grid_bg}
\end{figure*}

\begin{figure*}[t]
	\captionsetup[subfigure]{margin={0.30\linewidth,0pt}}  % centres (a), (b), ... under the plot box: left margin = L - R of the box (BOXES in make_figures_new.py)
	\centering
	\includegraphics[width=\textwidth]{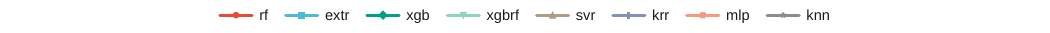}\\[2pt]
	\begin{subfigure}{0.195\textwidth}
		\includegraphics[width=\linewidth]{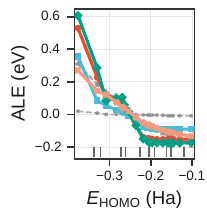}
		\caption{}\label{fig:grid_opt_a}
	\end{subfigure}\hfill
	\begin{subfigure}{0.195\textwidth}
		\includegraphics[width=\linewidth]{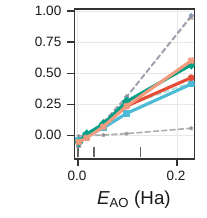}
		\caption{}\label{fig:grid_opt_b}
	\end{subfigure}\hfill
	\begin{subfigure}{0.195\textwidth}
		\includegraphics[width=\linewidth]{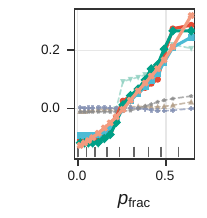}
		\caption{}\label{fig:grid_opt_c}
	\end{subfigure}\hfill
	\begin{subfigure}{0.195\textwidth}
		\includegraphics[width=\linewidth]{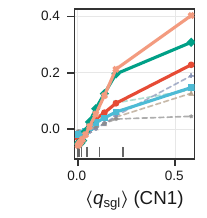}
		\caption{}\label{fig:grid_opt_d}
	\end{subfigure}\hfill
	\begin{subfigure}{0.195\textwidth}
		\includegraphics[width=\linewidth]{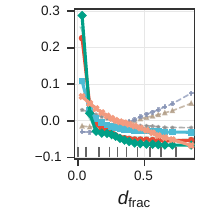}
		\caption{}\label{fig:grid_opt_e}
	\end{subfigure}\\[2pt]
	\begin{subfigure}{0.195\textwidth}
		\includegraphics[width=\linewidth]{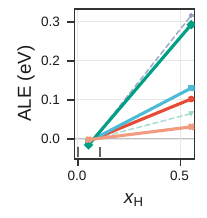}
		\caption{}\label{fig:grid_opt_f}
	\end{subfigure}\hfill
	\begin{subfigure}{0.195\textwidth}
		\includegraphics[width=\linewidth]{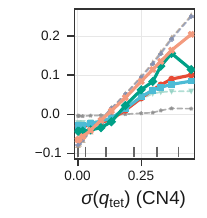}
		\caption{}\label{fig:grid_opt_g}
	\end{subfigure}\hfill
	\begin{subfigure}{0.195\textwidth}
		\includegraphics[width=\linewidth]{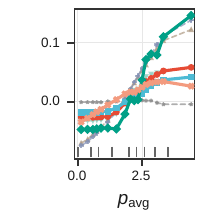}
		\caption{}\label{fig:grid_opt_h}
	\end{subfigure}\hfill
	\begin{subfigure}{0.195\textwidth}
		\includegraphics[width=\linewidth]{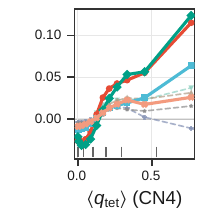}
		\caption{}\label{fig:grid_opt_i}
	\end{subfigure}\hfill
	\begin{subfigure}{0.195\textwidth}
		\includegraphics[width=\linewidth]{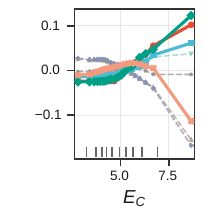}
		\caption{}\label{fig:grid_opt_j}
	\end{subfigure}
	\caption{As Fig.~\ref{fig:grid_n}, for the optB88vdW band gap (JARVIS, tier~2), in eV.
		$\langle q\rangle$ and $\sigma(q)$: mean and standard deviation of the single-bond (sgl) and tetrahedral (tet)
		order parameters.}
	\label{fig:grid_opt}
\end{figure*}

\begin{figure*}[t]
	\captionsetup[subfigure]{margin={0.30\linewidth,0pt}}  % centres (a), (b), ... under the plot box: left margin = L - R of the box (BOXES in make_figures_new.py)
	\centering
	\includegraphics[width=\textwidth]{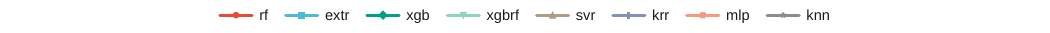}\\[2pt]
	\begin{subfigure}{0.195\textwidth}
		\includegraphics[width=\linewidth]{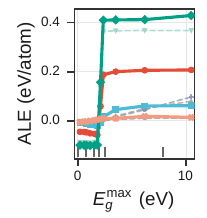}
		\caption{}\label{fig:grid_fe_a}
	\end{subfigure}\hfill
	\begin{subfigure}{0.195\textwidth}
		\includegraphics[width=\linewidth]{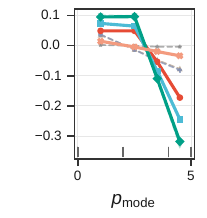}
		\caption{}\label{fig:grid_fe_b}
	\end{subfigure}\hfill
	\begin{subfigure}{0.195\textwidth}
		\includegraphics[width=\linewidth]{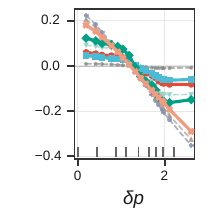}
		\caption{}\label{fig:grid_fe_c}
	\end{subfigure}\hfill
	\begin{subfigure}{0.195\textwidth}
		\includegraphics[width=\linewidth]{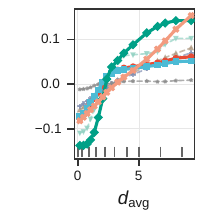}
		\caption{}\label{fig:grid_fe_d}
	\end{subfigure}\hfill
	\begin{subfigure}{0.195\textwidth}
		\includegraphics[width=\linewidth]{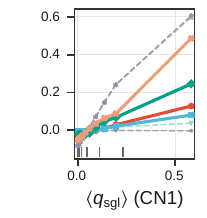}
		\caption{}\label{fig:grid_fe_e}
	\end{subfigure}\\[2pt]
	\begin{subfigure}{0.195\textwidth}
		\includegraphics[width=\linewidth]{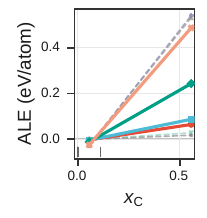}
		\caption{}\label{fig:grid_fe_f}
	\end{subfigure}\hfill
	\begin{subfigure}{0.195\textwidth}
		\includegraphics[width=\linewidth]{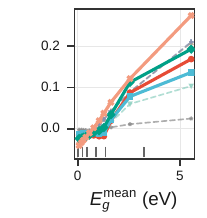}
		\caption{}\label{fig:grid_fe_g}
	\end{subfigure}\hfill
	\begin{subfigure}{0.195\textwidth}
		\includegraphics[width=\linewidth]{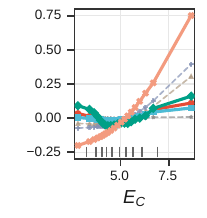}
		\caption{}\label{fig:grid_fe_h}
	\end{subfigure}\hfill
	\begin{subfigure}{0.195\textwidth}
		\includegraphics[width=\linewidth]{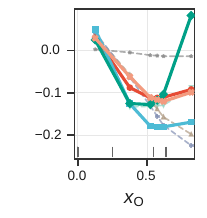}
		\caption{}\label{fig:grid_fe_i}
	\end{subfigure}\hfill
	\begin{subfigure}{0.195\textwidth}
		\includegraphics[width=\linewidth]{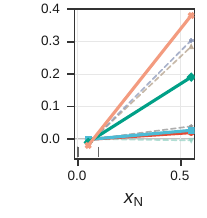}
		\caption{}\label{fig:grid_fe_j}
	\end{subfigure}
	\caption{As Fig.~\ref{fig:grid_n}, for the formation energy per atom (JARVIS, tier~2), in eV/atom.}
	\label{fig:grid_fe}
\end{figure*}

\begin{figure*}[t]
	\captionsetup[subfigure]{margin={0.30\linewidth,0pt}}  % centres (a), (b), ... under the plot box: left margin = L - R of the box (BOXES in make_figures_new.py)
	\centering
	\includegraphics[width=\textwidth]{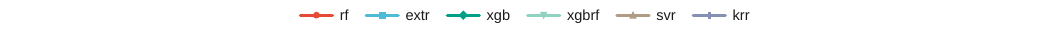}\\[2pt]
	\begin{subfigure}{0.195\textwidth}
		\includegraphics[width=\linewidth]{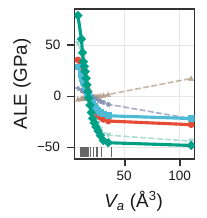}
		\caption{}\label{fig:grid_bm_a}
	\end{subfigure}\hfill
	\begin{subfigure}{0.195\textwidth}
		\includegraphics[width=\linewidth]{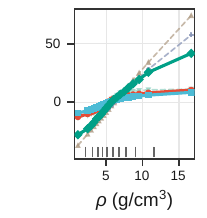}
		\caption{}\label{fig:grid_bm_b}
	\end{subfigure}\hfill
	\begin{subfigure}{0.195\textwidth}
		\includegraphics[width=\linewidth]{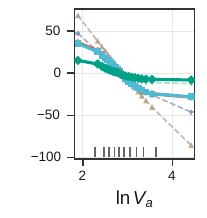}
		\caption{}\label{fig:grid_bm_c}
	\end{subfigure}\hfill
	\begin{subfigure}{0.195\textwidth}
		\includegraphics[width=\linewidth]{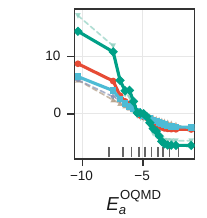}
		\caption{}\label{fig:grid_bm_d}
	\end{subfigure}\hfill
	\begin{subfigure}{0.195\textwidth}
		\includegraphics[width=\linewidth]{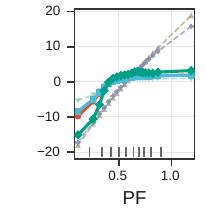}
		\caption{}\label{fig:grid_bm_e}
	\end{subfigure}\\[2pt]
	\begin{subfigure}{0.195\textwidth}
		\includegraphics[width=\linewidth]{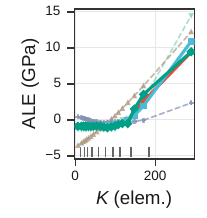}
		\caption{}\label{fig:grid_bm_f}
	\end{subfigure}\hfill
	\begin{subfigure}{0.195\textwidth}
		\includegraphics[width=\linewidth]{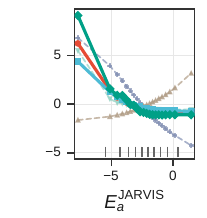}
		\caption{}\label{fig:grid_bm_g}
	\end{subfigure}\hfill
	\begin{subfigure}{0.195\textwidth}
		\includegraphics[width=\linewidth]{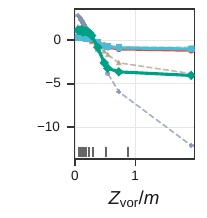}
		\caption{}\label{fig:grid_bm_h}
	\end{subfigure}\hfill
	\begin{subfigure}{0.195\textwidth}
		\includegraphics[width=\linewidth]{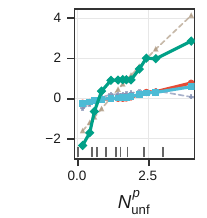}
		\caption{}\label{fig:grid_bm_i}
	\end{subfigure}\hfill
	\begin{subfigure}{0.195\textwidth}
		\includegraphics[width=\linewidth]{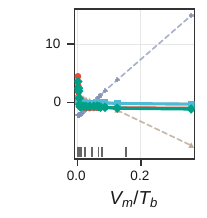}
		\caption{}\label{fig:grid_bm_j}
	\end{subfigure}
	\caption{As Fig.~\ref{fig:grid_n}, for the Voigt bulk modulus (JARVIS, tier~3, CFID descriptors), in GPa.}
	\label{fig:grid_bm}
\end{figure*}

Figures~\ref{fig:grid_n}--\ref{fig:grid_bm} show the ALE curves of the same descriptors. The TBmBJ band gap has no
tier-2 run (Sec.~\ref{sec:design}), so Fig.~\ref{fig:grid_opt} shows the optB88vdW band gap instead.

\emph{Amplitude.} Most often, the members agree on the direction of an effect but not on its size. For the formation
energy (Fig.~\ref{fig:grid_fe}), every member raises $E_f$ with the mean single-bond order parameter, by $0.08$
(\texttt{extr}) to $0.54$ eV/atom (\texttt{mlp}). For the bulk modulus (Fig.~\ref{fig:grid_bm}), the range of the
$V_a$ effect differs by a factor of $2.5$ among three tree models.

\emph{Functional form.} Tree models learn steps and plateaus, while smooth models learn nearly linear slopes. For the
refractive index (Fig.~\ref{fig:grid_n}), the tree members step sharply in the HOMO level near $-0.27$ Ha, whereas the
curves of the three kernel members are much flatter. For the formation energy, \texttt{xgb} and \texttt{rf} step by $0.2$--$0.5$ eV/atom
when the maximum elemental gap exceeds about $2$ eV, while \texttt{mlp} stays flat. For the bulk modulus, the tree
members saturate beyond $V_a\approx30$\,\AA$^3$/atom.

\emph{Interactions.} First-order ALE omits interactions, so in principle the differences could be compensated by
second-order terms. For two descriptor pairs that the members weight heavily, the maximum elemental gap and the HOMO
level for the refractive index, and $\ln V_a$ and $\rho$ for the tier-3 bulk modulus, the second-order ALE spans
$2$--$10\,\%$ of the sum of the two first-order ranges in the tree models and \texttt{mlp}, and carries at most $1\,\%$
of the variance of the combined effect (Table~S6 of the Supplemental Material). In the kernel models, whose
first-order effects of these descriptors are small, its range is at most $0.015$ for $n$ and $0.8$ GPa for $K_V$. The
differences between members are therefore not hidden in these interactions.

\emph{Sign.} Some descriptors show opposite effects in different members (Table~\ref{tab:delta}). They are rare and
are discussed in Sec.~\ref{sec:res_sign}.

%--------------------------------------------------------------------
\subsection{Quantitative summary across settings}\label{sec:res_quant}

Table~\ref{tab:quant} summarises the disagreement among the members of $\mathcal R_{0.05}$ in all $25$ settings. Three
regularities stand out.

First, the members agree only moderately on the ranking of descriptors and poorly on which matter most. The median
Spearman correlation of the importance vectors is $0.35$--$0.83$, and the median top-ten Jaccard index $0.11$--$0.67$:
two members typically share two to eight of their ten most important descriptors. The range of Eq.~\eqref{eq:ale_imp}
can be set by sparsely populated end bins, for instance of rare elemental fractions. With the data-weighted standard
deviation of the effect, $\mathrm{SD}_i[g^{(m)}_j(\mathbf x_i)]$, as importance, in which every material counts once,
the medians are $0.33$--$0.82$ and $0.18$--$0.67$, a tree member and a smooth member share as few of their top ten
(median Jaccard index $0.18$ with either measure), and each member keeps a median of eight of its ten most important
descriptors (Table~S7 of the Supplemental Material). The disagreement in ranking is therefore not an artefact of the
importance measure.

Second, the functional form is organised by model family. In the nine settings with a smooth member, the median shape
distance between a tree-based and a smooth model is $0.33$--$0.79$, against $0.10$--$0.30$ between two tree models.
Members of the same family learn similar shapes, and the main split is between families. It is not the only source of
shape differences: in the $16$ sets with only tree members the tree--tree distance is $0.14$--$0.37$ (median $0.18$),
and for the magnetic moment at tier~2 it reaches the tree--smooth range. The split is not an artefact
of the kernel approximation: for the MP tasks, the exact and the approximate version of the same kernel model have a
median shape distance of $0.04$ (\texttt{svr}) and $0.11$ (\texttt{krr}), while either version is $0.29$--$0.64$
from the tree members (medians $0.35$ and $0.40$ for the exact models, $0.34$ and $0.36$ for the approximations). This is in line with the
inductive biases of tree-based and neural models on tabular data \cite{grinsztajn2022,shwartz2022}. Section~\ref{sec:baseline}
shows that the disagreement between tree families is itself larger than the variation within one family.

Third, sign conflicts are rare. With the data-weighted trend of Eq.~\eqref{eq:trend} and a threshold of $5\,\%$ of the
best test RMSE per SD, they affect $25$ descriptors in $9$ of the $25$ settings, at most $6.3\,\%$ of the descriptors of
a setting, and only one descriptor at tier~3.

\begin{table*}[t]
	\caption{Disagreement among the members of $\mathcal R_{0.05}$ (sizes in Table~\ref{tab:perf}). $\rho_s$: median
		Spearman correlation of the importance vectors; $J_{10}$: median Jaccard index of top-ten lists; $D_{\rm shape}$:
		median shape distance, Eq.~\eqref{eq:dshape}, over all member pairs and the twenty most important descriptors,
		and the same median restricted to tree--tree (T--T) and tree--smooth (T--S) pairs; sign: number (fraction) of descriptors with a sign
		conflict in the data-weighted trend (threshold $0.05\times$ best RMSE per SD); resolved: of those inside a
		multi-descriptor correlation cluster, how many vanish at cluster level. Values for every pair of members and every
		conflict are in Tables~S2 and~S3 of the Supplemental Material.}
	\label{tab:quant}
	\centering
	\footnotesize
	\setlength{\tabcolsep}{4.5pt}
	\begin{tabular}{@{}lll c cc ccc cc@{}}
		\toprule
		Property                & DB & Tier & $|\mathcal R|$ & $\rho_s$ & $J_{10}$ & $D_{\rm shape}$ & T--T & T--S & sign         & resolved \\
		\midrule
		$n$                     & MP & T2   & 6              & 0.38     & 0.11     & 0.27            & 0.26 & 0.33 & 10 (6.3\,\%) & 4/7      \\
		$E_g$                   & MP & T2   & 5              & 0.44     & 0.33     & 0.27            & 0.16 & 0.33 & 2 (1.2\,\%)  & 1/1      \\
		$\varepsilon_\infty$    & MP & T2   & 6              & 0.43     & 0.18     & 0.29            & 0.30 & 0.36 & 2 (1.2\,\%)  & 2/2      \\
		$\varepsilon_{\rm ion}$ & MP & T2   & 5              & 0.35     & 0.29     & 0.38            & 0.21 & 0.55 & 0            & --       \\
		$\varepsilon_{\rm tot}$ & MP & T2   & 4              & 0.40     & 0.18     & 0.29            & 0.18 & 0.38 & 1 (0.6\,\%)  & 0/1      \\
		$E_g^{\rm optB88}$      & J  & T1   & 3              & 0.67     & 0.54     & 0.14            & 0.14 & --   & 0            & --       \\
		$E_g^{\rm optB88}$      & J  & T2   & 4              & 0.36     & 0.39     & 0.21            & 0.15 & 0.41 & 1 (0.6\,\%)  & 1/1      \\
		$E_g^{\rm optB88}$      & J  & T3   & 3              & 0.74     & 0.54     & 0.14            & 0.14 & --   & 0            & --       \\
		$E_g^{\rm mBJ}$         & J  & T1   & 3              & 0.66     & 0.54     & 0.15            & 0.15 & --   & 0            & --       \\
		$E_g^{\rm mBJ}$         & J  & T3   & 3              & 0.74     & 0.33     & 0.20            & 0.20 & --   & 0            & --       \\
		$E_f$                   & J  & T2   & 4              & 0.48     & 0.29     & 0.25            & 0.10 & 0.42 & 3 (1.8\,\%)  & 3/3      \\
		$E_f$                   & J  & T3   & 3              & 0.61     & 0.43     & 0.16            & 0.16 & --   & 1 (0.1\,\%)  & 0/1      \\
		$m$                     & J  & T2   & 3              & 0.74     & 0.67     & 0.37            & 0.37 & --   & 0            & --       \\
		$m$                     & J  & T3   & 2              & 0.66     & 0.18     & 0.24            & 0.24 & --   & 0            & --       \\
		$K_V$                   & J  & T1   & 4              & 0.41     & 0.30     & 0.33            & 0.17 & 0.79 & 2 (2.2\,\%)  & 1/2      \\
		$K_V$                   & J  & T2   & 4              & 0.40     & 0.34     & 0.33            & 0.21 & 0.48 & 3 (1.8\,\%)  & 3/3      \\
		$K_V$                   & J  & T3   & 3              & 0.61     & 0.67     & 0.19            & 0.19 & --   & 0            & --       \\
		$G_V$                   & J  & T1   & 3              & 0.83     & 0.67     & 0.19            & 0.19 & --   & 0            & --       \\
		$G_V$                   & J  & T3   & 3              & 0.66     & 0.54     & 0.21            & 0.21 & --   & 0            & --       \\
		$S_n$                   & J  & T1   & 3              & 0.69     & 0.54     & 0.21            & 0.21 & --   & 0            & --       \\
		$S_n$                   & J  & T2   & 3              & 0.67     & 0.43     & 0.15            & 0.15 & --   & 0            & --       \\
		$S_n$                   & J  & T3   & 3              & 0.69     & 0.43     & 0.18            & 0.18 & --   & 0            & --       \\
		$S_p$                   & J  & T1   & 3              & 0.71     & 0.67     & 0.14            & 0.14 & --   & 0            & --       \\
		$S_p$                   & J  & T2   & 3              & 0.64     & 0.67     & 0.17            & 0.17 & --   & 0            & --       \\
		$S_p$                   & J  & T3   & 3              & 0.69     & 0.33     & 0.17            & 0.17 & --   & 0            & --       \\
		\bottomrule
	\end{tabular}
\end{table*}

%--------------------------------------------------------------------
\subsection{Disagreement beyond hyperparameter noise}\label{sec:baseline}

Is the disagreement between families larger than the variation within one family? For the five MP tasks we trained
$24$ hyperparameter variants of each family ($32$ of \texttt{knn}) on a $60/20/20$ split into training, validation and
test sets, after removing target values more than $1.5$ interquartile ranges outside the quartiles (on a logarithmic
scale for $n$ and the dielectric constants). ALE was computed for every variant on the test set, as in
Sec.~\ref{sec:method}. We take as near-optimal every variant within $0.05$ of the best validation $R^2$: $71$--$123$
variants per task, from six or seven families including \texttt{krr}, \texttt{svr} and \texttt{mlp}. Every pair of
near-optimal variants is compared with the metrics of Sec.~\ref{sec:method}.

\begin{table}[t]
	\caption{Disagreement within and between model families, MP tasks, tier~2. Medians over pairs of near-optimal
		variants (validation $R^2$ within $0.05$ of the best). W: same family, different hyperparameters; T: two different
		tree-based families; TS: a tree-based and a smooth model.}
	\label{tab:baseline}
	\centering
	\footnotesize
	\setlength{\tabcolsep}{3pt}
	\begin{tabular}{@{}l ccc ccc ccc@{}}
		\toprule
		                        & \multicolumn{3}{c}{$D_{\rm shape}$} & \multicolumn{3}{c}{$J_{10}$} & \multicolumn{3}{c}{$\rho_s$}                                           \\
		\cmidrule(lr){2-4}\cmidrule(lr){5-7}\cmidrule(lr){8-10}
		Task                    & W                                   & T                            & TS                           & W    & T    & TS   & W    & T    & TS   \\
		\midrule
		$n$                     & 0.08                                & 0.15                         & 0.31                         & 0.54 & 0.43 & 0.18 & 0.87 & 0.71 & 0.35 \\
		$E_g$                   & 0.11                                & 0.18                         & 0.38                         & 0.67 & 0.54 & 0.18 & 0.87 & 0.72 & 0.43 \\
		$\varepsilon_\infty$    & 0.08                                & 0.15                         & 0.34                         & 0.54 & 0.43 & 0.18 & 0.87 & 0.70 & 0.31 \\
		$\varepsilon_{\rm ion}$ & 0.11                                & 0.22                         & 0.42                         & 0.54 & 0.25 & 0.18 & 0.88 & 0.69 & 0.25 \\
		$\varepsilon_{\rm tot}$ & 0.12                                & 0.21                         & 0.40                         & 0.54 & 0.25 & 0.11 & 0.87 & 0.63 & 0.33 \\
		\bottomrule
	\end{tabular}
\end{table}

The result is unambiguous (Table~\ref{tab:baseline}). For every task and every metric, disagreement grows from
variants of one family, to two tree-based families, to a tree-based and a smooth model. The shape distance between two
tree-based families is about twice the within-family value, and that between a tree-based and a smooth model three to
four times. Two variants of one family share seven or more of their ten most important descriptors; two near-optimal
models from different tree-based families share four to seven, and a tree-based and a smooth model two or three. The ordering does not depend on the tolerance: at $\varepsilon=0.02$ the shape distance between tree-based
families is $0.18$--$0.24$ against $0.08$--$0.12$ within families, and the top-ten Jaccard index $0.25$--$0.43$
against $0.54$--$0.82$. The variants differ only in their hyperparameters. To add seed and sample noise, we retrained \texttt{xgb},
\texttt{extr}, \texttt{rf} and \texttt{mlp} for the refractive index in the main protocol with five further random
seeds and once on a bootstrap resample of the training set, with the hyperparameters of the original models and the same
test set. Two runs of one model that differ only in the seed have a median shape distance of $0.05$, a top-ten Jaccard
index of $0.67$ and an importance correlation of $0.95$; with a bootstrap resample the values are $0.07$, $0.54$ and
$0.89$. Between two tree families in the same runs they are $0.20$, $0.33$ and $0.54$, and between a tree model and
\texttt{mlp} $0.52$, $0.05$ and $0.18$. Seed and sample noise is thus of the size of the hyperparameter variation within
a family (Table~\ref{tab:baseline}, column W) and well below the disagreement between families. The largest seed effect
is in \texttt{xgb} (median shape distance $0.12$). The \texttt{mlp} curves are stable under a change of seed ($0.06$),
but its importance ranking is not ($J_{10}=0.25$, $\rho_s=0.39$), so the ranking of a single \texttt{mlp} should not be
read descriptor by descriptor. The disagreement between near-optimal models is therefore a property of the model
family, not noise from tuning, seed or training sample.

%--------------------------------------------------------------------
\subsection{Sign conflicts: end points versus data}\label{sec:res_sign}

Table~\ref{tab:delta} lists the sign conflicts of the refractive index, where kernel members oppose the tree members, and
of the tier-2 bulk modulus, where \texttt{mlp} does. Next to the net effect $\Delta\mathrm{ALE}$ it gives the
data-weighted trend. The two measures agree in sign here, but $\Delta\mathrm{ALE}$ is set by the two end bins, and in
other cases it misleads. For the formation energy, the net effect of the maximum $p$-valence count in \texttt{xgb} is
$+0.048$ eV/atom, but the whole rise occurs in the last bin, which holds $13$ of the $10\,949$ test materials; the
data-weighted trend is $-0.004$ eV/atom/SD, of opposite sign.

Every effect involved in a sign conflict is smaller than the test RMSE of the models concerned: $|\Delta\mathrm{ALE}|\le
	0.13$ for the refractive index, against an RMSE of $0.24$--$0.29$, and $\le12.4$ GPa for the bulk modulus, against
$27$--$29$ GPa. The ALE describes a shift of the average prediction while the RMSE is a per-sample error, so the
comparison is heuristic. It nevertheless shows that test error is not a sensitive probe of these effects: a model can
reverse them without a noticeable change in accuracy. The same holds for large effects confined to small
sub-populations. Only $7\,\%$ of the formation-energy test materials contain fluorine, so \texttt{mlp} can attach a
fluoride effect to the fluorine fraction that is three to six times larger than in the tree members
(Sec.~\ref{sec:phys_fe}) with little effect on the RMSE over the whole test set.

\begin{table*}[t]
	\caption{Net ALE change $\Delta\mathrm{ALE}$ over the descriptor range and, in parentheses, the data-weighted trend
		$\beta$ (Eq.~\ref{eq:trend}, per SD), for every descriptor with a sign conflict among the members of
		$\mathcal R_{0.05}$. Top: refractive index (MP, tier~2); bottom: bulk modulus (JARVIS, tier~2), in GPa. $\tau$:
		conflict threshold ($0.05\times$ best RMSE). --: not a member. Last column: whether the conflict vanishes when
		the effect is summed over the descriptor's correlation cluster ($|\rho_s|\ge0.8$). $s_{\min}$, $d_{\rm range}$:
		minimum $s$-valence count and range of $d$-valence counts of the constituent elements; $q_{\rm sqp}$, $q_{\rm trp}$,
		$q_{\rm pp}$: square co-planar, trigonal pyramidal and pentagonal pyramidal order parameters.}
	\label{tab:delta}
	\centering
	\footnotesize
	\setlength{\tabcolsep}{3pt}
	\resizebox{\textwidth}{!}{%
		\begin{tabular}{@{}l ccccccc c@{}}
			\toprule
			Descriptor                         & \texttt{rf}         & \texttt{extr}       & \texttt{xgb}         & \texttt{svr}        & \texttt{svrx}       & \texttt{krrx}       & \texttt{mlp}        & cluster \\
			\midrule
			\multicolumn{9}{@{}l}{\emph{Refractive index (MP, tier~2)}; $\tau=0.0119$}                                                                                                                              \\
			$N^{\max}_{\rm val}$               & $-0.037$ ($-0.010$) & $-0.007$ ($-0.002$) & $-0.038$ ($-0.014$)  & $+0.048$ ($+0.013$) & $+0.038$ ($+0.010$) & $+0.059$ ($+0.017$) & --                  & yes     \\
			$\langle q_{\rm sqp}\rangle$ (CN4) & $+0.012$ ($+0.003$) & $+0.008$ ($+0.002$) & $+0.011$ ($+0.002$)  & $-0.069$ ($-0.015$) & $+0.088$ ($+0.017$) & $+0.007$ ($+0.005$) & --                  & yes     \\
			$\langle q_{\rm trp}\rangle$ (CN4) & $+0.009$ ($+0.002$) & $+0.005$ ($+0.001$) & $+0.025$ ($+0.005$)  & $+0.075$ ($+0.017$) & $-0.084$ ($-0.022$) & $-0.034$ ($-0.005$) & --                  & yes     \\
			$\sigma(q_{\rm pp})$ (CN6)         & $+0.014$ ($+0.004$) & $+0.005$ ($+0.002$) & $+0.032$ ($+0.012$)  & $-0.050$ ($-0.016$) & $-0.015$ ($-0.006$) & $-0.033$ ($-0.007$) & --                  & yes     \\
			$E_{\rm LUMO}$                     & $+0.014$ ($+0.006$) & $+0.030$ ($+0.012$) & $-0.049$ ($-0.013$)  & $+0.123$ ($+0.036$) & $+0.021$ ($+0.006$) & $+0.072$ ($+0.023$) & --                  & no      \\
			$s_{\min}$                         & $-0.000$ ($-0.000$) & $-0.001$ ($-0.000$) & $-0.000$ ($-0.000$)  & $-0.039$ ($-0.018$) & $+0.029$ ($+0.014$) & $+0.032$ ($+0.015$) & --                  & no      \\
			$d_{\rm range}$                    & $-0.025$ ($-0.011$) & $-0.021$ ($-0.009$) & $-0.012$ ($-0.005$)  & $+0.058$ ($+0.025$) & $-0.005$ ($-0.002$) & $-0.045$ ($-0.020$) & --                  & no      \\
			$N^{p}_{\rm unf,mean}$             & $+0.048$ ($+0.012$) & $+0.016$ ($+0.004$) & $+0.125$ ($+0.027$)  & $+0.074$ ($+0.012$) & $+0.041$ ($+0.007$) & $-0.117$ ($-0.021$) & --                  & no      \\
			$E_g^{\max}$ (eV)                  & $-0.059$ ($-0.017$) & $-0.085$ ($-0.024$) & $-0.048$ ($-0.014$)  & $+0.044$ ($+0.012$) & $+0.027$ ($+0.008$) & $+0.036$ ($+0.011$) & --                  & no      \\
			$E_g^{\rm mode}$ (eV)              & $-0.030$ ($-0.011$) & $-0.046$ ($-0.015$) & $+0.003$ ($+0.001$)  & $+0.075$ ($+0.017$) & $+0.019$ ($+0.005$) & $-0.032$ ($-0.004$) & --                  & no      \\
			\midrule
			\multicolumn{9}{@{}l}{\emph{Bulk modulus (JARVIS, tier~2), GPa}; $\tau=1.34$}                                                                                                                           \\
			$d_{\rm avg}$                      & $+2.025$ ($+0.951$) & $+2.200$ ($+0.913$) & $+6.072$ ($+2.649$)  & --                  & --                  & --                  & $-7.509$ ($-2.240$) & yes     \\
			$N^{d}_{\rm unf,max}$              & $+0.195$ ($+0.504$) & $+1.581$ ($+1.400$) & $-2.578$ ($-0.686$)  & --                  & --                  & --                  & $-4.528$ ($-1.674$) & yes     \\
			$N^{\max}_{\rm unf}$               & $-4.470$ ($-1.153$) & $-1.479$ ($-0.357$) & $-12.353$ ($-3.079$) & --                  & --                  & --                  & $+7.368$ ($+1.631$) & yes     \\
			\bottomrule
		\end{tabular}}
\end{table*}

%====================================================================
\section{What the models agree on: physics at the level of descriptor groups}\label{sec:physics}

\begin{figure*}[t]
	\captionsetup[subfigure]{margin={0.13\linewidth,0pt}}  % centres (a), (b), ... under the plot box: left margin = L - R of the box (BOXES in make_figures_new.py)
	\centering
	\includegraphics[width=\textwidth]{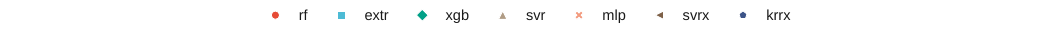}\\[2pt]
	\begin{subfigure}{0.49\textwidth}
		\includegraphics[width=\linewidth]{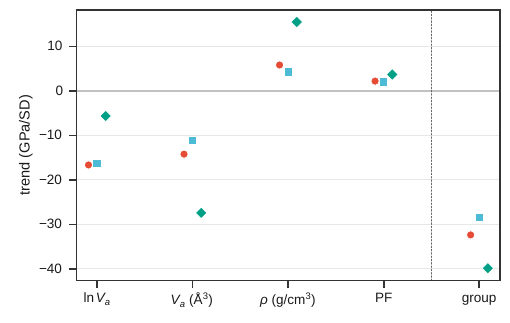}
		\caption{}\label{fig:groups_kv}
	\end{subfigure}\hfill
	\begin{subfigure}{0.49\textwidth}
		\includegraphics[width=\linewidth]{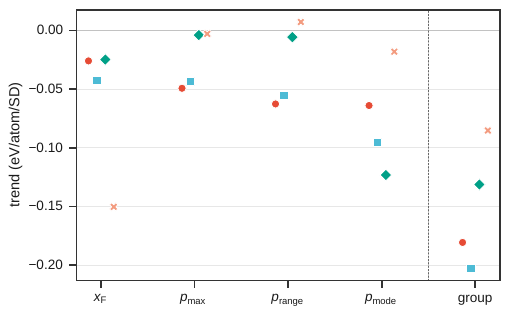}
		\caption{}\label{fig:groups_ef}
	\end{subfigure}\\[2pt]
	\begin{subfigure}{0.49\textwidth}
		\includegraphics[width=\linewidth]{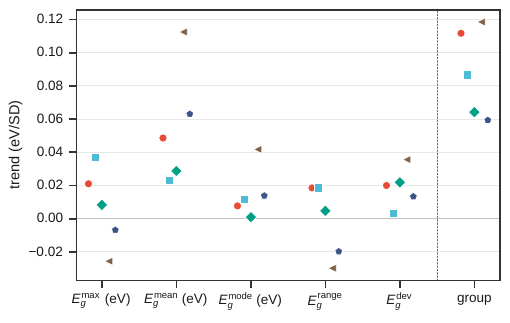}
		\caption{}\label{fig:groups_eg}
	\end{subfigure}\hfill
	\begin{subfigure}{0.49\textwidth}
		\includegraphics[width=\linewidth]{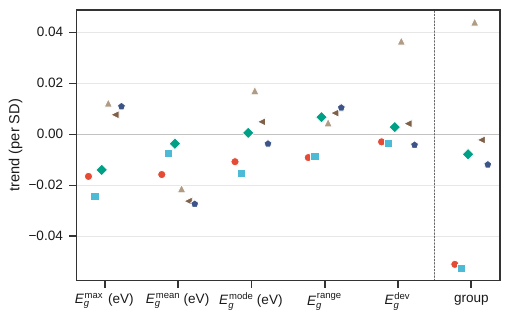}
		\caption{}\label{fig:groups_n}
	\end{subfigure}
	\caption{Data-weighted trends, Eq.~\eqref{eq:trend}, of individual descriptors and of their group sum (right of the
		dotted line) for the members of $\mathcal R_{0.05}$. (\protect\subref{fig:groups_kv}) Bulk modulus, volume descriptors
		(tier~3). (\protect\subref{fig:groups_ef}) Formation energy, fluorine fraction and $p$-valence statistics (tier~2).
		(\protect\subref{fig:groups_eg}) Band gap and (\protect\subref{fig:groups_n}) refractive index, statistics of the elemental
		ground-state band gaps (MP, tier~2). Group trends are per SD of the first principal component of the
		group.}
	\label{fig:groups}
\end{figure*}

The disagreements of Sec.~\ref{sec:results} would be troubling if they meant that near-optimal models encode
contradictory physics. Using the group trends defined in Sec.~\ref{sec:method}, we now show that most of them are
different \emph{allocations} of a single physical trend among correlated descriptors (Fig.~\ref{fig:groups}), and we
identify the cases where they are not.

\subsection{Bulk modulus and volume per atom}\label{sec:phys_bm}
The bulk modulus decreases with interatomic distance; for tetrahedral semiconductors $B\propto d^{-3.5}$
\cite{cohen1985}. In every member the ALE decreases with $V_a$ and $\ln V_a$ and increases with density and packing
fraction (Fig.~\ref{fig:grid_bm}), steeply at small volume and, in the tree members, nearly flat beyond
$V_a\approx30$\,\AA$^3$/atom. How the effect is divided among the volume descriptors, however, differs
	[Fig.~\ref{fig:groups_kv}]. The trend on $\ln V_a$ is $-16.6$ and $-16.4$ GPa/SD in \texttt{rf} and \texttt{extr} but
$-5.6$ GPa/SD in \texttt{xgb}, and the trend on $V_a$ ranges from $-11$ to $-27$ GPa/SD. Single-descriptor trends thus
differ by a factor of up to three. Summed over the group ($\ln V_a$, $V_a$, $\rho$, PF), the trends of the three members
are $-28$, $-32$ and $-40$ GPa/SD: they agree to within a factor of $1.4$. All six models, members or not, lie in the
same range ($-28$ to $-40$ GPa/SD), and the shear modulus behaves alike ($-12.5$ to $-20$ GPa/SD). For tree models the
allocation between $\ln V_a$ and $V_a$ is exactly undetermined: the two descriptors have identical rank order
(Spearman $\rho_s=1.000$), so any division of the effect between them gives the same predictions. Only the group effect
is a property of the model. A practitioner who interpreted only \texttt{xgb} would rank $\ln V_a$ far below $V_a$
(Fig.~\ref{fig:heat_kv}); one who interpreted \texttt{rf} would rank them equal.

The learned volume law can be compared with known physics. The summed effect of $\ln V_a$ and $V_a$ depends on $V_a$
alone, and a fit of $A\,V_a^{-k}+C$ to it ($C$ only absorbs the zero-mean centring of ALE; it is not a residual
modulus) gives $k=0.77$ (95\,\% bootstrap interval $0.69$--$0.83$) for \texttt{xgb} and
$k=0.54$--$0.55$ ($0.48$--$0.60$) for \texttt{extr} and \texttt{rf}. Cohen's relation for tetrahedral semiconductors,
$B\propto d^{-3.5}$, corresponds to $k=3.5/3=1.17$ \cite{cohen1985}; it is a reference for covalent solids only, since
the JARVIS set also contains metals, ionic and van der Waals solids, for which the volume dependence differs. A direct fit of $\ln K_V$ to $\ln V_a$ over the
test materials gives $k=1.42$ ($1.38$--$1.47$). All members thus attach a weaker volume dependence to the volume
descriptors than the data show. This is expected for a first-order effect: the direct fit also contains the covariation
of volume with composition, which the models can attribute to chemical descriptors such as the elemental bulk modulus.
The members also differ in the exponent itself, by a factor of $1.4$, well beyond its bootstrap uncertainty. Even where
the near-optimal models agree on the direction and approximate size of a group effect, the functional law one would
read from them is not unique.

\subsection{Formation energy and halide chemistry}\label{sec:phys_fe}
All members agree that fluorine and oxygen lower the formation energy: the trends of the F fraction are $-0.025$ to
$-0.150$ eV/atom/SD and those of the O fraction $-0.041$ to $-0.090$ eV/atom/SD. They differ in where they place the
halide effect [Fig.~\ref{fig:groups_ef}]. The smooth member \texttt{mlp} attaches it to the fluorine fraction itself
($-0.150$ eV/atom/SD, against $-0.025$ to $-0.043$ for the tree members). The tree members attach it to the
$p$-valence statistics, whose large values ($N_p=5$) are the compositional signature of a halogen: summed over the
maximum, range and mode of the $p$-valence count, their trends are $-0.11$ to $-0.18$ eV/atom/SD, against $-0.011$ for
\texttt{mlp}. Taken separately, the two parts of the effect differ between members by factors of six (F fraction) and
sixteen ($p$ valence). Summed over the F fraction and the $p$-valence statistics, every member is negative ($-0.085$ to
$-0.203$ eV/atom/SD), and the spread falls to a factor of $2.4$. This group is defined chemically, not by correlation:
the F fraction and $p_{\max}$ have a Spearman correlation of only $0.41$, because most compounds contain no fluorine. A
purely statistical clustering would not find it.

\subsection{Band gap, refractive index and the elemental gap}\label{sec:phys_moss}
For the band gap (MP), the members have no sign conflict, and the five statistics of the elemental ground-state gaps
form a group whose trend is positive in every member ($+0.06$ to $+0.12$ eV/SD), the exact kernel models
included, and in every other model
	[Fig.~\ref{fig:groups_eg}]. The group trend is also positive in every member for the optB88vdW gap at tiers~2
and~3, including \texttt{mlp} at tier~2, and for the TBmBJ gap at tier~3, and in all $76$ near-optimal hyperparameter variants of Sec.~\ref{sec:baseline}
($+0.07$ to $+0.18$ eV/SD). Every near-optimal model has learned that a wide-gap constituent widens the gap.

The refractive index is the case in which the members disagree at group level [Fig.~\ref{fig:groups_n}]. The
group trends of \texttt{extr} and \texttt{rf} are negative ($-0.053$ and $-0.051$ per SD), those of \texttt{xgb} and of
the exact kernel models are small ($-0.008$ for \texttt{xgb}, $-0.002$ for \texttt{svrx} and $-0.012$ for
\texttt{krrx}, against the threshold $\tau=0.012$), and that of the approximate \texttt{svr} is positive ($+0.044$).
Known physics points in one direction here. Band gap and refractive index are inversely related, empirically through
the Moss rule $n^4E_g\approx\text{const}$ \cite{moss1950,ravindra2007} and microscopically through the Penn model,
$\varepsilon_\infty\approx1+(\hbar\omega_p/E_g)^2$ \cite{penn1962}. These are approximate relations between properties,
not laws obeyed by every compound. Still, since all models agree that wide-gap constituents raise $E_g$, they lead one
to expect such constituents to lower $n$. Two tree members attribute this effect to the elemental-gap group;
\texttt{xgb} and the exact kernel models attribute almost none of it to the group, and \texttt{svr} the opposite.

Do the predictions themselves follow the relation? We take the $223$ materials that are in the test sets of both the
$n$ and the $E_g$ runs and have a DFT gap above $0.5$ eV. For the DFT values, the Spearman correlation between $n$ and
$E_g$ is $-0.74$ and the slope of $\ln n$ against $\ln E_g$ is $-0.30$ (Moss: $-1/4$). The predictions of every member
reproduce this, with correlations of $-0.75$ to $-0.81$ and slopes of $-0.27$ to $-0.33$: \texttt{svr} ($-0.77$,
$-0.31$) and \texttt{svrx} ($-0.81$, $-0.30$) as well as the tree models. The members therefore do not differ in
whether their predictions obey the Moss relation, but in which descriptors carry it. \texttt{svrx}, as accurate as
\texttt{xgb}, predicts the inverse relation as faithfully as the tree models without a net effect of the elemental-gap
group. Which descriptors carry the relation can be measured directly. On the $1181$ test materials of the $n$ run with a
gap above $0.5$ eV, we split the covariance of each member's predicted $n$ with the DFT value of $\ln E_g$ into the covariances of its
summed first-order effects over descriptor groups fixed in advance. In every member the elemental-gap group carries
little of it: $3$--$4\,\%$ in \texttt{extr} and \texttt{rf}, below $1\,\%$ in \texttt{xgb} and the exact kernel
models, and $-2.5\,\%$ in \texttt{svr}. The $p$-electron descriptors (statistics of $p$-valence and unfilled
$p$ counts, $p$-electron fraction) carry $13$--$28\,\%$ in every member, and the element fractions of pnictogens,
chalcogens and halogens $4$--$10\,\%$ in the kernel members against $1$--$3\,\%$ in the tree members; the first-order
effects together account for $55$--$85\,\%$. This does not contradict the Moss or Penn relation, which concern the gap
of the compound: the elemental gaps are only one compositional proxy for it, set mainly by the electronegative
nonmetals, and the anion fractions and $p$-electron statistics are proxies for the same anion chemistry and bond
ionicity. All members carry the relation mostly through $p$-electron and other descriptors; they differ in the smaller
part that they place on the elemental gaps or on the anion fractions. The same holds for the electronic dielectric constant, which for
the MP materials is the square of the refractive index: the group lowers it in the tree members and in \texttt{mlp}
($-0.13$, $-0.22$, $-0.25$ and $-0.06$ per SD for \texttt{xgb}, \texttt{extr}, \texttt{rf} and \texttt{mlp}), but not
in the exact kernel members ($-0.011$ and $+0.036$, $\tau=0.055$), and the predictions of all members follow the Penn
relation (correlations $-0.72$ to $-0.81$ between predicted $\varepsilon_\infty$ and predicted $E_g$). Among the
near-optimal hyperparameter variants of Sec.~\ref{sec:baseline}, the group trend for $n$ is below $-\tau$ in every
variant of \texttt{extr}, \texttt{rf} and \texttt{xgbrf} and in $22$ of $24$ variants of \texttt{xgb}; in the smooth
families it is close to zero (medians $-0.002$, $+0.005$ and $0.000$ for \texttt{krr}, \texttt{svr} and
\texttt{mlp}), and $4$ of the $16$ \texttt{mlp} variants are above $+\tau$.

Tree models of this accuracy thus place part of the effect expected from the Moss and Penn relations on the
elemental-gap descriptors; smooth models of the same accuracy predict the same relation without it. A group trend that
matches known physics is therefore one possible attribution of a relation the model has learned, not a test of whether
it has learned it. One caveat applies: models trained on DFT data inherit the DFT relation between $n$ and $E_g$, so
agreement of the predictions is expected for any accurate model and is a weak test. The case shows that
cross-property relations can be checked on the predictions, and that agreement there does not single out one
attribution.

\subsection{Systematic test}\label{sec:phys_sys}
To check that these cases are representative, we repeated the group analysis for every sign conflict of
Table~\ref{tab:quant}, with clusters defined by correlation ($|\rho_s|\ge0.8$; Sec.~\ref{sec:method}). Of the $25$
conflicts in the $25$ settings, $21$ involve a descriptor that belongs to a multi-descriptor cluster, and $15$ of these
vanish when the effect is summed over the cluster. For example, the maximum $p$-valence count has opposite trends in
\texttt{mlp} ($-0.028$ eV/SD) and the tree members ($+0.009$ to $+0.033$) for the optB88vdW gap, but its five-descriptor
$p$-valence cluster has positive trends in all four members ($+0.08$ to $+0.19$ eV/SD). Of the ten conflicts that
remain, six belong to the refractive index, the setting with three kernel members, among them the elemental-gap
conflict above, which there opposes \texttt{extr} and \texttt{rf} to \texttt{svr}. Five of the six involve a kernel
member against one or more tree members, and one, in the range of $d$-valence counts, opposes \texttt{svr} to the two
exact kernel models. Two further conflicts oppose an exact kernel model to tree members: the LUMO level for the MP band
gap (\texttt{svrx} against \texttt{xgb}) and an unfilled-orbital cluster for $\varepsilon_{\rm tot}$ (\texttt{krrx}
against the three trees). One is an unfilled-orbital statistic of the bulk modulus at tier~1, where \texttt{mlp} is opposed to the tree members. This
conflict also survives at group level: summed over the maximum, range and mean deviation of the number of unfilled
orbitals, the trend is $+3.6$ GPa/SD for \texttt{mlp}, but $-2.4$ and $-1.6$ GPa/SD for \texttt{xgb} and \texttt{rf}
($\tau=1.5$ GPa). We know of no simple physical relation that decides it, since the bulk modulus of transition-metal
compounds is not monotonic in $d$-band filling. The last conflict is a CFID ratio descriptor for the formation energy at
tier~3, just above the threshold. These two JARVIS conflicts depend on the tolerance: each needs a member $0.020$ below
the best in $R^2$ (\texttt{mlp} for the bulk modulus, \texttt{rf} for the formation energy), and neither appears at
$\varepsilon=0.01$ or among statistically tied models. At these two rules no unresolved conflict remains in any of the
$25$ settings (Table~S5). Nine of the ten unresolved conflicts thus involve a smooth member. Together with the chemically defined groups above, this supports one picture: the near-optimal models largely
share the physical trends at the level of descriptor groups and differ in how these are distributed over redundant
descriptors, and the exceptions involve smooth models.

%====================================================================
\section{Controls}\label{sec:controls}
Three controls separate the disagreement from the labels, from the target and from the test distribution. Two further
checks are in the Supplemental Material: with the same three models, disagreement changes little with the completeness
of the descriptors (Sec.~S2), and near-optimal classifiers for metallicity, magnetism and stability give conflicting
labels to $5$--$11\,\%$ of the test materials, with the same family organisation as the regression curves (Sec.~S3).

\subsection{Choice of model versus choice of functional}\label{sec:functional}
The optB88vdW and TBmBJ band gaps of JARVIS are modelled with the same descriptors at tiers~1 and~3. This allows a
direct comparison of two sources of variation: the ML model, and the exchange-correlation functional used to generate
the labels. In the main runs the two gaps cover different materials ($17\,941$ and $5\,863$ test materials at tier~3).
We therefore retrained every model on the materials that have both gaps ($17\,766$ at tier~3, $12\,176$ at tier~1),
with one split for both functionals and the protocol of Sec.~\ref{sec:design}. For the forty descriptors with the
largest trends, we correlate the trend vectors $\beta^{(m)}_j$ across descriptors. The members of both near-optimal
sets are \texttt{xgb}, \texttt{extr} and \texttt{rf}, as in the main runs. At tier~3, the same model trained on the two
functionals gives correlations of $0.95$--$0.98$, and two different members trained on the same functional a median
of $0.88$ (range $0.79$--$0.94$). At tier~1 the values are $0.98$--$0.99$ and $0.94$ ($0.90$--$0.97$). On the same
materials, the choice among near-optimal models therefore shifts the learned trends more than the choice between a
GGA-type functional and a meta-GGA-type potential. With the materials of the main runs, which differ between the
functionals, the two effects appear similar ($0.89$--$0.95$ against $0.87$ at tier~3, $0.96$ against $0.93$ at
tier~1): part of the apparent effect of the functional is a change of sample. Models outside $\mathcal R_{0.05}$
differ much more from each other: over all pairs of models the median correlation is $0.43$ (tier~3) and $0.60$
(tier~1).

\subsection{Targets with a known law}\label{sec:knownlaw}
\begin{figure*}[t]
	\captionsetup[subfigure]{margin={0.12\linewidth,0pt}}  % centres (a), (b), ... under the plot box: left margin = L - R of the box (BOXES in make_figures_new.py)
	\centering
	\includegraphics[width=\textwidth]{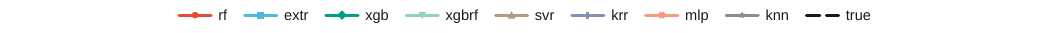}\\[2pt]
	\begin{subfigure}{0.49\textwidth}
		\includegraphics[width=\linewidth]{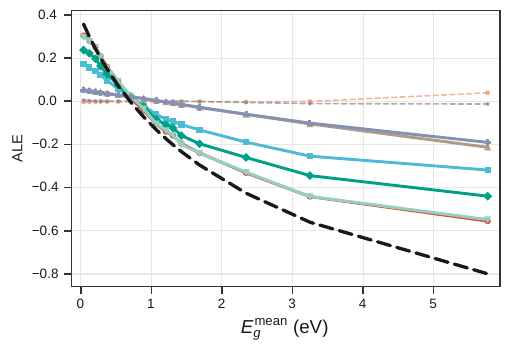}
		\caption{}\label{fig:kl_n_single}
	\end{subfigure}\hfill
	\begin{subfigure}{0.49\textwidth}
		\includegraphics[width=\linewidth]{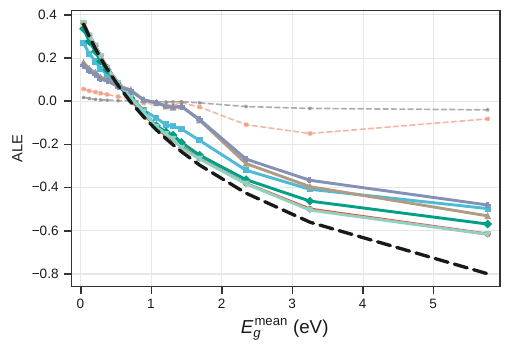}
		\caption{}\label{fig:kl_n_group}
	\end{subfigure}\\[2pt]
	\begin{subfigure}{0.49\textwidth}
		\includegraphics[width=\linewidth]{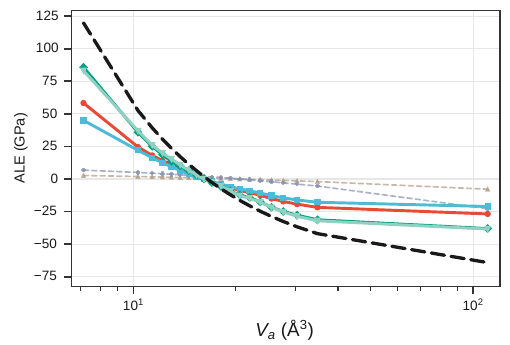}
		\caption{}\label{fig:kl_kv_single}
	\end{subfigure}\hfill
	\begin{subfigure}{0.49\textwidth}
		\includegraphics[width=\linewidth]{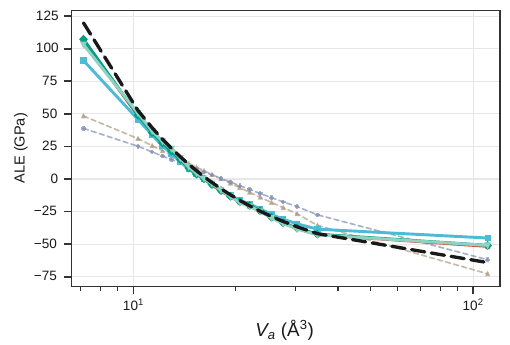}
		\caption{}\label{fig:kl_kv_group}
	\end{subfigure}
	\caption{Targets with a known law. ALE of the law's descriptor, (\protect\subref{fig:kl_n_single}) and (\protect\subref{fig:kl_kv_single}),
	and of its correlation cluster, (\protect\subref{fig:kl_n_group}) and (\protect\subref{fig:kl_kv_group}) (summed
	first-order effects, averaged in the bins of the law's descriptor), for every model, against the exact effect of the law (black
	dashes). (\protect\subref{fig:kl_n_single}), (\protect\subref{fig:kl_n_group}) $n_{\rm syn}=[95/(E_g^{\rm mean}+1)]^{1/4}+$noise on
	the MP refractive-index materials; descriptor $E_g^{\rm mean}$; cluster: maximum, mean, range and mean deviation
	of the elemental gaps. (\protect\subref{fig:kl_kv_single}), (\protect\subref{fig:kl_kv_group}) $K_{\rm syn}=A V_a^{-1.17}+$noise on
	the JARVIS bulk-modulus materials (tier~3); descriptor $V_a$ (logarithmic axis); cluster: $V_a$ and $\ln V_a$. Solid lines: members of
	$\mathcal R_{0.05}$; dashed: other models. The exact kernel models on $n_{\rm syn}$ (\texttt{svrx}, \texttt{krrx}; not
	drawn) follow their approximations (Sec.~\ref{sec:knownlaw}).}
	\label{fig:knownlaw}
\end{figure*}

The disagreement could reflect a genuinely ambiguous structure--property relation rather than the models. To separate
the two, we replaced the target of two real tasks by a known law of one descriptor plus noise, keeping the real
descriptors, materials and split, and trained every model with the main protocol. For the refractive index we used
$n_{\rm syn}=[95/(E_g^{\rm mean}+1)]^{1/4}$, a Moss-like law of the mean elemental gap; for the tier-3 bulk modulus,
$K_{\rm syn}=A\,V_a^{-1.17}$, with Cohen's volume exponent \cite{cohen1985} and $A$ chosen so that the median equals
that of $K_V$. Gaussian noise with a standard deviation of $0.3$ times that of the law gives a best test $R^2$ of
$0.91$ in both cases, as in the real tasks. Since each law depends on a single descriptor, its ALE is known exactly
(Fig.~\ref{fig:knownlaw}, black dashes).

Every near-optimal member ranks the law's descriptor first, or, for $K_{\rm syn}$, its logarithm $\ln V_a$. For
$n_{\rm syn}$, $\mathcal R_{0.05}$ contains the four tree models and the kernel models \texttt{svr}, \texttt{krr} and
the exact \texttt{svrx} ($R^2=0.86$--$0.91$); the exact \texttt{krrx} ($0.81$) falls outside. The tree models reproduce the shape of the law on its descriptor (shape distance $0.08$ to the
true curve) but only $42$--$74\,\%$ of its amplitude; the rest goes to the three other statistics of the elemental gaps,
which are correlated with it ($|\rho_s|\ge0.8$). \texttt{svr}, \texttt{krr} and \texttt{svrx} place only $6$--$9\,\%$ of their total
ALE importance on the law's descriptor, with $21$--$24\,\%$ of the amplitude and a shape distance of $0.32$--$0.35$
[Fig.~\ref{fig:kl_n_single}]; the exact \texttt{svrx} behaves like its approximation, so this is not an artefact of
the random features. Summed over the correlation cluster [Fig.~\ref{fig:kl_n_group}], every member recovers
the law, with shape distances of $0.07$ (tree models) and $0.29$--$0.30$ (kernel models) and $56$--$85\,\%$ of the amplitude.
For $K_{\rm syn}$ the members are the four tree models. They recover the shape on $V_a$ (shape distance $0.02$--$0.05$)
but divide the amplitude between $V_a$ and $\ln V_a$ in model-specific proportions: the share of $\ln V_a$ in the total
importance ranges from $0.15$ (\texttt{xgb}) to $0.46$ (\texttt{extr}) [Fig.~\ref{fig:kl_kv_single}]. Summed over the two
descriptors, the law is recovered with shape distances of $0.03$--$0.07$ and $74$--$86\,\%$ of its amplitude
	[Fig.~\ref{fig:kl_kv_group}]. \texttt{svr} and \texttt{krr}, just outside $\mathcal R_{0.05}$ here, spread the law over
hundreds of descriptors ($2\,\%$ of their importance on $V_a$ and $\ln V_a$). An isotropic Gaussian kernel measures
distance in all $1557$ standardised descriptors, of which two carry the law, so the law contributes little to the
kernel distance and the fitted function is spread over many descriptors.

Three conclusions follow. First, an unambiguous law does not remove the disagreement. On $n_{\rm syn}$ the median shape
distance among the members over their top twenty descriptors is $0.29$ ($0.40$ between tree and kernel models),
exceeded in only four of the $25$ real settings, because the members disagree on the small effects they attach to
descriptors that do not enter the law. On $K_{\rm syn}$ the median is $0.50$, but almost all of the twenty curves are
of this kind: over the three descriptors whose mean importance reaches $0.05$ times the best RMSE, it is $0.13$.
Second, near-optimal accuracy does not imply a faithful attribution: \texttt{svr}, $0.023$ below the best $R^2$,
attributes less than a quarter of the law's amplitude to the descriptor that defines it. Third, near-optimal models
agree with each other, and with the truth, at the level of correlated descriptor groups. This is the level at which we
interpret the real tasks in Sec.~\ref{sec:physics}.

\subsection{Out-of-distribution test}\label{sec:ood}
Near-optimal models that attribute an effect differently need not extrapolate alike. We retrained all eight models and the exact kernel models for
$n$ and $E_g$ (MP) with one chemical family held out as the test set: fluorides, oxides without fluorine, and sulfides,
selenides and tellurides without fluorine or oxygen. Hyperparameters were searched on the remaining materials with the
candidates of the original runs (Table~\ref{tab:ood}). In distribution, \texttt{xgb} is the most accurate, with
\texttt{svrx} tied for $n$. Out of
distribution, the ranking depends on the held-out family. For the refractive index of oxides, the tree members reach
RMSEs of $0.51$--$0.61$, against $0.30$--$0.32$ for the kernel members (\texttt{svr}, \texttt{svrx}, \texttt{krrx}),
so the members of $\mathcal R_{0.05}$ differ by a factor of two; for chalcogenides the order reverses within the
kernel family, with \texttt{svrx} best ($0.48$) and \texttt{krrx} worst ($1.10$). For the band gap of chalcogenides,
\texttt{xgb} is best ($0.64$ eV), \texttt{svrx} close ($0.68$ eV) and \texttt{krr} worst ($1.28$ eV). On fluorides the
members agree within $25\,\%$ ($n$) and $12\,\%$ ($E_g$). No family
extrapolates best everywhere, and models that are tied in distribution can differ by a factor of two outside it.
Two mechanisms are plausible, although we have not separated them. A tree model predicts a constant beyond the range of
descriptor values seen in training, so it cannot continue a trend into a family that lies at the edge of that range;
a Gaussian-kernel model reverts to its mean far from the training data, which costs most where the held-out family's
targets lie systematically away from that mean, as the small gaps of the chalcogenides do. Holding out the oxides
also removes more than $40\,\%$ of the materials from training. Nor
does a physically plausible attribution predict extrapolation here: \texttt{extr} and \texttt{rf}, whose
elemental-gap group trend follows the Moss expectation (Sec.~\ref{sec:phys_moss}), have the largest errors among the
members for oxides. A milder split, in which no composition occurs in both the training and the test set of the
ensemble data (Sec.~\ref{sec:baseline}), lowers the test $R^2$ of the best variant of each family by at most $0.05$, except for
\texttt{xgb} ($0.02$--$0.07$).

The disagreement among the members is itself informative here. With the members fixed in distribution, the median
spread of their predictions on every held-out family is $1.5$--$5.2$ times its in-distribution value, so it signals a
shifted test set; it ranks the errors of individual materials only weakly (Spearman correlation between spread and
error $-0.15$ to $0.39$). Averaging the members pays off: the plain average of the members of $\mathcal R_{0.05}$ has a
lower RMSE than \texttt{xgb} on all six held-out sets, by $1$--$21\,\%$ (oxides, $n$: $0.40$ against $0.51$), while in
distribution it is within $2\,\%$ of \texttt{xgb}.

\begin{table*}[t]
	\caption{Test RMSE when one chemical family of the MP data is held out: fluorides (F), oxides without fluorine (O),
		and sulfides, selenides and tellurides without F or O (S/Se/Te). In distr.: RMSE on the random test set of the
		main runs (for \texttt{svrx} and \texttt{krrx}, of the exact-kernel runs); $^*$: member of $\mathcal R_{0.05}$
		there. Average of $\mathcal R_{0.05}$: RMSE of the plain average of the starred models.}
	\label{tab:ood}
	\centering
	\footnotesize
	\begin{tabular}{@{}l cccc cccc@{}}
		\toprule
		                               & \multicolumn{4}{c}{Refractive index} & \multicolumn{4}{c}{Band gap (eV)}                                                       \\
		\cmidrule(lr){2-5}\cmidrule(l){6-9}
		Model                          & in distr.                            & F                                 & O     & S/Se/Te & in distr. & F    & O    & S/Se/Te \\
		\midrule
		\texttt{xgb}                   & 0.239$^*$                            & 0.351                             & 0.510 & 0.557   & 0.63$^*$  & 1.69 & 1.04 & 0.64    \\
		\texttt{extr}                  & 0.246$^*$                            & 0.348                             & 0.611 & 0.616   & 0.66$^*$  & 1.70 & 1.03 & 0.78    \\
		\texttt{rf}                    & 0.260$^*$                            & 0.355                             & 0.592 & 0.669   & 0.69$^*$  & 1.73 & 1.05 & 0.76    \\
		\texttt{xgbrf}                 & 0.313                                & 0.363                             & 0.504 & 0.732   & 0.81      & 1.77 & 1.10 & 0.74    \\
		\texttt{svr}                   & 0.286$^*$                            & 0.315                             & 0.303 & 0.568   & 0.80      & 1.66 & 1.07 & 0.79    \\
		\texttt{krr}                   & 0.298                                & 0.375                             & 0.323 & 0.610   & 0.85      & 1.68 & 1.11 & 1.28    \\
		\texttt{svrx}                  & 0.240$^*$                            & 0.337                             & 0.306 & 0.481   & 0.72$^*$  & 1.54 & 1.04 & 0.68    \\
		\texttt{krrx}                  & 0.262$^*$                            & 0.283                             & 0.317 & 1.100   & 0.68$^*$  & 1.67 & 1.06 & 0.83    \\
		\texttt{mlp}                   & 0.336                                & 0.561                             & 0.428 & 0.732   & 0.74      & 1.48 & 1.11 & 1.00    \\
		\texttt{knn}                   & 0.305                                & 0.400                             & 0.437 & 0.783   & 0.91      & 1.84 & 1.35 & 1.31    \\
		\midrule
		average of $\mathcal R_{0.05}$ & 0.235                                & 0.309                             & 0.404 & 0.549   & 0.64      & 1.64 & 0.99 & 0.60    \\
		\midrule
		test materials                 & 1325                                 & 939                               & 2823  & 1285    & 1356      & 939  & 2828 & 1324    \\
		\bottomrule
	\end{tabular}
\end{table*}

%====================================================================
\section{Implications for interpretable materials machine learning}\label{sec:implications}

The results suggest a simple protocol for extracting structure--property relations with machine learning.
\begin{enumerate}
	\item Report the near-optimal set, not only the best model, together with the RMSE ratio implied by the chosen
	      tolerance.
	\item Interpret several members, from different families, with the same correlation-robust method, and compare
	      their disagreement with the variation within one family and between random seeds.
	\item Summarise effects with data-weighted trends rather than end points.
	\item State physical conclusions for descriptor groups that the members agree on.
	\item Check known physical relations, such as cross-property constraints, on the predictions of every member.
	      Agreement there is necessary, but, as for the refractive index, it does not single out one attribution.
	\item Where predictions outside the training distribution matter, average the members rather than choosing one.
	      Their spread signals a shifted test set (Sec.~\ref{sec:ood}).
\end{enumerate}
One constructive remedy follows, tested on the MP tasks; a second is proposed as an outlook.

\subsection{Heterogeneous Rashomon-set ensemble}\label{sec:rem_ens}
Rather than choosing one member of $\mathcal R_\varepsilon$, one can combine them. We pool the base estimators of several
homogeneous ensembles \cite{breiman1996,breiman2001rf,geurts2006,chen2016}, with random-Fourier-feature approximations
of the kernel regressors \cite{rahimi2007}, rank them by validation loss and keep the best
\cite{zhou2002,caruana2004,martinez2009}:
\begin{equation}
	\hat f_{k}(\mathbf x)=\frac{1}{k}\sum_{h\in\mathcal P_k}h(\mathbf x).
	\label{eq:topk}
\end{equation}
Uniform weights ensure that every retained member counts equally in the explanation; learned weights, as in stacking
\cite{wolpert1992}, would let the combiner favour one family. For the squared loss \cite{krogh1995},
\begin{multline}
	\bigl(\hat f_{k}(\mathbf x)-y\bigr)^2=\frac{1}{k}\sum_{h\in\mathcal P_k}\bigl(h(\mathbf x)-y\bigr)^2\\
	-\frac{1}{k}\sum_{h\in\mathcal P_k}\bigl(h(\mathbf x)-\hat f_{k}(\mathbf x)\bigr)^2 ,
	\label{eq:ambiguity}
\end{multline}
so the ensemble is never worse than its average member, and any gain over that member comes from the diversity that a Rashomon set supplies
\cite{rudin2024,lakshminarayanan2017,fort2019}, balanced against member accuracy by the pruning
\cite{kuncheva2003,brown2005}. Since Eq.~\eqref{eq:ale_est} is linear in $\hat f$ for fixed bins, the ALE of the ensemble
is exactly the mean of the member ALEs,
\begin{equation}
	\hat f^{\,(k)}_{j,\mathrm{ALE}}(x)=\frac{1}{k}\sum_{h\in\mathcal P_k}\hat f^{\,(h)}_{j,\mathrm{ALE}}(x).
	\label{eq:ale_pool}
\end{equation}
Allocations among redundant descriptors are thereby averaged, while the group effects, on which the members agree, are
preserved.

We built this ensemble for the five MP tasks from the $200$ hyperparameter variants of Sec.~\ref{sec:baseline}. From
each family we keep the five variants with the highest validation $R^2$, and of these the ones whose validation $R^2$
is within $10\,\%$ of the best; this leaves $29$--$39$ members from six to eight families (Table~\ref{tab:ensemble}).
This rule differs from the tolerance $\varepsilon=0.05$ used elsewhere: it caps every family at five variants, so that
no family dominates the pool through the number of its near-optimal variants, but it also admits weaker variants.
The ensemble does not improve accuracy: its test $R^2$ is $0.001$--$0.022$ below that of the best single model, which is
\texttt{xgb} for all five tasks. Its explanation, however, is much more reproducible than that of any single member. We
split the retained members $200$ times at random into two halves and compare the ALE of the two half-ensembles. They
share nine or ten of their ten most important descriptors, and their importance vectors have a Spearman correlation of
$0.97$--$0.98$. Two single retained members share three to five, with a correlation of $0.36$--$0.50$. The ensemble also
reads the cross-property physics of Sec.~\ref{sec:phys_moss} consistently: its elemental-gap group trend is
$+0.117$ eV/SD for the band gap, $-0.018$ per SD for the refractive index (above $\tau=0.010$) and $-0.107$ per SD for
$\varepsilon_\infty$, although its smooth members individually show little or no effect for $n$. Three caveats apply.
Both halves keep the same mix of families, so the comparison measures the dependence on the particular members, not on
the choice of families; averaging $15$--$20$ curves reduces their variance by construction; and the uniform average
weights each family by its number of retained members. The pooled explanation is thus reproducible for a given pool of
families, but it reflects that choice and is not by itself closer to the true structure--property relation: it shows
what the pooled near-optimal models share, which is what Sec.~\ref{sec:physics} argues should be reported. The ensemble is
therefore best seen as a way to obtain a stable explanation at no material cost in accuracy, not as a way to improve
accuracy in distribution. Out of distribution, pooling also hedges: even the plain average of the members of
$\mathcal R_{0.05}$ is more accurate than \texttt{xgb}, the best model in distribution, on every held-out chemical
family of Sec.~\ref{sec:ood}.

\begin{table}[t]
	\caption{Heterogeneous ensemble, MP tasks, tier~2. $k$: retained members. Test $R^2$ of the ensemble and of the best
		single variant (\texttt{xgb}). Explanation stability, medians over $200$ random splits: two disjoint
		half-ensembles (halves) and two single retained members (single); $\rho_s$, $J_{10}$ and $D_{\rm shape}$ as in
		Table~\ref{tab:quant}. The test $R^2$ differ from Table~\ref{tab:perf} because these runs use the split and the
		outlier filter of Sec.~\ref{sec:baseline}.}
	\label{tab:ensemble}
	\centering
	\footnotesize
	\setlength{\tabcolsep}{2.5pt}
	\begin{tabular}{@{}l c cc ccc ccc@{}}
		\toprule
		                        &     & \multicolumn{2}{c}{Test $R^2$} & \multicolumn{3}{c}{Halves} & \multicolumn{3}{c}{Single}                                                                \\
		\cmidrule(lr){3-4}\cmidrule(lr){5-7}\cmidrule(lr){8-10}
		Task                    & $k$ & Ens.                           & Best                       & $\rho_s$                   & $J_{10}$ & $D_{\rm sh}$ & $\rho_s$ & $J_{10}$ & $D_{\rm sh}$ \\
		\midrule
		$n$                     & 39  & 0.899                          & 0.901                      & 0.98                       & 1.00     & 0.02         & 0.36     & 0.18     & 0.28         \\
		$E_g$                   & 35  & 0.826                          & 0.833                      & 0.98                       & 0.82     & 0.02         & 0.50     & 0.33     & 0.33         \\
		$\varepsilon_\infty$    & 36  & 0.865                          & 0.868                      & 0.98                       & 0.82     & 0.01         & 0.40     & 0.33     & 0.25         \\
		$\varepsilon_{\rm ion}$ & 29  & 0.585                          & 0.589                      & 0.98                       & 0.82     & 0.03         & 0.44     & 0.25     & 0.28         \\
		$\varepsilon_{\rm tot}$ & 39  & 0.574                          & 0.596                      & 0.97                       & 0.82     & 0.03         & 0.37     & 0.18     & 0.38         \\
		\bottomrule
	\end{tabular}
\end{table}

\subsection{Outlook: consensus descriptor groups}\label{sec:rem_fs}
Test error cannot separate descriptors that carry signal from descriptors that a model exploits because of database
artefacts or its own inductive bias \cite{geirhos2020,lapuschkin2019}, and random-split test errors can be inflated by
redundancy in the data \cite{li2023,meredig2018}. Let $\mathcal G$ be the members of $\mathcal R_\varepsilon$ for a
given property and $\mathcal C$ a partition of the descriptors into groups. The consensus set
\begin{multline}
	\mathcal S=\Bigl\{\, G\in\mathcal C \;:\; \operatorname{sgn}\beta_G^{(m)}=\operatorname{sgn}\beta_G^{(m')}\ \ \forall\, m,m'\in\mathcal G\\
	\text{with}\ \bigl|\beta_G^{(m)}\bigr|,\bigl|\beta_G^{(m')}\bigr|>\tau \Bigr\}
	\label{eq:consensus}
\end{multline}
retains the groups on whose direction all responding members agree. This is an ensemble feature-selection scheme
\cite{saeys2008,kalousis2007} in which agreement on the direction of the effect, rather than selection frequency
\cite{meinshausen2010}, is the criterion, in the spirit of Ref.~\cite{laberge2023}. Section~\ref{sec:physics} shows why the
criterion must act on groups: applied to single descriptors, it would discard the maximum $p$-valence count for the
optB88vdW gap, although the effect of its $p$-valence cluster is unanimous (Sec.~\ref{sec:phys_sys}). We do not test the scheme here: doing so
requires a choice of the partition $\mathcal C$ and the threshold $\tau$, and a comparison of models retrained on
$\mathcal S$ with models trained on all descriptors. The groups identified in Sec.~\ref{sec:physics} indicate what
$\mathcal S$ would contain for the four properties studied there.

%====================================================================
\section{Limitations and outlook}\label{sec:limitations}

\emph{Scope of the retraining controls.} Exact kernel models, the seed and bootstrap baseline, the second-order ALE,
the known-law targets and the out-of-distribution splits were run for the Materials Project tasks and, where the
descriptors were available, for the CFID tier of JARVIS. The JARVIS settings at tiers~1 and~2 rest on the
random-feature approximations of the kernel models, which are rarely near-optimal; with exact kernels these settings
would probably have more smooth members, and so more disagreement between families. The seed baseline covers one task,
the interaction check two descriptor pairs, and the known laws depend on one descriptor each; an additive law over
several descriptor groups would test the group-level reading more severely.

\emph{Sample sets.} The functional comparison and two of the tier comparisons (Sec.~S2) were repeated
on matched material sets; the other properties of Table~S8 are compared on the materials of the main runs, which
differ between tiers. Matching reduces the training sets by up to a third (tier~2) and
lowers the test $R^2$ by up to $0.05$.

\emph{Attribution.} The decomposition of the band-gap--refractive-index relation in Sec.~\ref{sec:phys_moss} rests on
first-order effects, which account for $55$--$85\,\%$ of the predicted covariance; the rest is not attributed to
descriptors. Agreement of the predictions with that relation is a weak test, because models trained on DFT data inherit
the DFT relation.

\emph{Design.} Of the $24$ JARVIS (property, tier) combinations, $20$ are present; the TBmBJ gap and the shear modulus
lack tier~2, and the formation energy and the magnetic moment lack tier~1. At tier~3 only six models were trained. We
study one attribution method, ALE; SHAP values or gradient-based attributions would allocate effects among correlated
descriptors differently, and graph neural networks, which learn their own representation, would need a different
notion of a descriptor group. Symbolic regression by compressed sensing (SISSO) \cite{ouyang2018}, the main alternative
route to explicit structure--property formulas, faces the same question, since many formulas reach nearly the same
error; the group-level reading proposed here could be applied to its near-optimal formulas. Outliers are removed per
target before the split (MP), so each property has its own split (the test sets of $n$ and $E_g$ share $223$ materials
with a gap above $0.5$ eV), and the $347$--$408$ materials with the largest dielectric constants are excluded; the
conclusions concern the bulk of each distribution.

%====================================================================
\section{Conclusions}\label{sec:conclusions}

In $25$ materials-property settings, models from different families reach practically the same test error.
Interpreted with a common correlation-robust method, these near-optimal models disagree on which descriptors matter,
and on the size and shape of their effects, with a clear split between tree-based and smooth models. The disagreement
is larger than the variation due to hyperparameters, random seed or training sample, it survives exact kernel models
and the strictest membership rule, and it is not an interaction effect. Selecting and interpreting the single best
model therefore gives an incomplete account of what the data support. The disagreement has a structure that physics
can use. Sign reversals are rare, below the test error, and inflated by sparse end bins. Most of the disagreement is a
reallocation of physical trends among correlated descriptors, and the trends themselves are shared by all near-optimal
models at group level, as known-law targets confirm. Agreement of the predictions with a cross-property relation does
not decide between attributions, and models tied in distribution can extrapolate very differently; their average
extrapolates better than the best of them in distribution. Structure--property
relations extracted by machine learning should therefore be stated for descriptor groups, checked for agreement across
the near-optimal set, and tested against known physical constraints on the predictions before being interpreted.

\begin{acknowledgments}
	This work was funded by the Selective Excellence Research Initiative (SERI), SRMIST. We acknowledge HPCC, SRMIST
	and PARAM Smriti, National Supercomputing Mission (NSM), for computational facilities.
\end{acknowledgments}

\section*{Data Availability}
The data that support the findings of this article, including the material identifiers, data splits, trained
models, ALE evaluations and the code for all analyses, are available from the authors upon reasonable request.

\bibliographystyle{unsrt}
\bibliography{biblio}

\end{document}